# Sensitivity Analysis of Grid-Battery Service Life and Revenue: A Demonstration with SAGE

Marcus M. Noack[1] and Stephen J. Harris[2,*]

[1] Applied Mathematics and Computational Research Division, Lawrence Berkeley National Laboratory, 1 Cyclotron Road, Berkeley, CA 94720, USA; MarcusNoack@lbl.gov

[2] Energy Storage Division, Lawrence Berkeley National Laboratory, 1 Cyclotron Road, Berkeley, CA 94720, USA; SJHarris@lbl.gov

[*] Correspondence: SJHarris@lbl.gov

**ABSTRACT:**

We demonstrate a strategy for sensitivity analysis of grid-battery service life and revenue, using the SAGE simulator as a worked example. The strategy simulates fleets across declared ranges of uncertain aging and operating parameters, fits Gaussian-process models to the results, ranks the parameters for each outcome, and checks selected predictions with further simulations. In the example, ten parameters were varied jointly in 1,320 simulated fleets of 100 lithium iron phosphate grid storage systems, each serving until its energy capacity fell to 80% of its initial value or the 25-year simulation ended. Further simulations supported the leading estimated influences on average service. Calendar-aging curves with equal loss after one year at fixed conditions could still produce service lives differing by several years. Changing the outcome changed the priorities: variation in aging among systems mattered more for early retirement than for average service, and discharge duration affected the tradeoff between service and revenue. An evolving duck-curve price schedule, not a forecast, illustrated how assumed market conditions and dispatch parameters can change the results. Rankings and effect sizes depend on this model's aging laws, operating rules and parameter ranges; other studies can reuse the strategy but should not assume the same rankings.

# 1. INTRODUCTION

Predictions of how long a grid battery will last depend on aging measurements, on the equations fitted to those measurements, and on how the battery is operated. Predictions of how much it will earn depend on all of these and on electricity prices. A sensitivity analysis asks which of a model's uncertain parameters most affect its predictions[1].

The companion paper by Harris, Esquivel, and Gasper[2], which we call the model paper, describes SAGE (Synthetic Aging for a Grid Environment) and its physical assumptions. SAGE simulates, hour by hour, the operation of a fleet of grid storage systems. We call each simulated storage system a module, so in this paper a module is a whole storage system and not a single cell. The modules differ in manufacturing quality and in cell temperature, which depends on the position in a battery rack assigned to each module[3]. Each module retires when its modeled energy capacity falls to 80% of its initial value, which is a state of health of 0.80. Aging experiments often report charge capacity, which can decline at a different rate from energy capacity[4, 5], and Section 2.1 states how the model relates the two.

Our purpose is to demonstrate how sensitivity analysis can guide the examination of a grid-battery model. We use SAGE as a worked example: which parameters have the largest influence on average service, how does the answer change for early retirement or revenue, and which predicted sensitivities survive direct simulation checks? The leading influences suggest questions to investigate in other systems. We do not assume that their numerical effects or exact ordering transfer to another battery.

We use two assumed daily electricity-price patterns to illustrate how operating conditions can affect that analysis. The static pattern repeats from year to year, while the evolving duck-curve pattern develops lower midday prices and a later evening peak. The scenarios also differ in average price and daily range. Future prices are unknown; these are illustrative conditions for the sensitivity study, not forecasts of prices, service life or project income.

## 1.1 Literature review

Sensitivity analysis explores model responses across parameter ranges. A Gaussian-process emulator is a statistical model fitted to simulation results. It estimates results at combinations of parameters that have not been simulated and expresses uncertainty in those estimates. This can reduce the number of costly simulations and help select which combinations to simulate next. Their predictions and stated uncertainty must be checked against simulations withheld from fitting.[1,6-11,12-14,8, 10, 15, 16]

Parameters can be ranked by how much the predicted outcome responds to a small change in each parameter, or by how much each parameter contributes to variation in outcomes across the tested ranges. These approaches need not give the same ranking. We use the first approach, averaging the size of the response across settings, and fit the statistical models with the gpCAM software.[17-19,20-22]

Battery studies have applied sensitivity analysis and statistical emulators to cell aging, parameter identification, electrochemical models and thermal runaway. Supplementary Table S2 compares representative designs.[23,24,25,26,27,28,29,30] Our earlier work addressed population durability testing and prediction from early measurements. Forecasts learned from synthetic battery histories also motivate examining the assumptions used to generate those histories.[31,32, 33,34]

Studies of storage systems link aging models and uncertainty to dispatch, thermal control and economic outcomes. Their different objectives reinforce the need to define the outcome before ranking parameters.[35,36, 37,38, 39,40,41,42] Related methods are used across energy-system models and for simulators with random components.[43-47,48-50,51,52] Storage valuations commonly use assumed future price scenarios or random price processes whose statistical properties stay constant over time. Because dispatch affects both degradation and earnings, lifetime and revenue sensitivities must be examined separately.[53-56,57-59,60-65]

## 1.2 Approach

We simulate combinations of ten aging and operating parameters across declared ranges, fit statistical models that connect the simulation results, estimate which parameters most change each outcome, and check selected estimates with further simulations. Thus, we are searching a 10-dimensional parameter space. The main text follows this workflow through the leading influences and practical examples. The SI retains the full rankings, fitting strategy, smaller effects and diagnostic checks, together with an extended literature overview in Section S16.3.

A setting is one combination of parameter values. Agreement between an emulator and the simulator checks this approximation; it does not validate the simulator for a physical battery.

# 2. MATERIALS AND METHODS

## 2.1 Reference system and varied parameters

Each simulated storage system, called a module, is rated at 1,000 kW and 6,100 kWh. It retires when its modeled energy capacity falls to 80% of its initial value, or remains in service until the 25-year simulation ends. A fleet contains 100 modules sharing one weather and price history but differing in modeled aging losses and rack-related temperatures.

The aging laws use the formulation of Gasper et al.[66] for Sony/Murata lithium iron phosphate cells. In these laws, calendar loss is the capacity lost with time, at a rate that depends on temperature and state of charge. Cycling loss is the additional loss from charging and discharging, and it has a long-term term and a separate term for early use. The battery community has developed degradation laws that describe the loss of cell *charge* capacity at constant *current*. SAGE applies the same fractional loss to the module's *energy* capacity at constant *power*, since grid storage systems operate at constant power, and it measures how much a module has cycled by its energy throughput, the total energy charged and discharged. Applying the same fractional loss is a modeling assumption, because charge and energy can be lost at different rates[4, 5]. Future experiments that measure the loss of energy capacity during use at constant power would be valuable, since energy capacity is more relevant to the energy a grid storage system can supply than is charge capacity[4]. Supplementary Sections S1, S3 and S11 give the published source laws and how SAGE implements them.

Table 1 defines the ten parameters and their tested ranges. Calendar-loss[66] scale multiplies the capacity loss associated with time. Two cycling-law parameters answer different questions. The cycling-loss[66] ratio sets how much loss has accumulated after 1,000 equivalent full cycles at depth of discharge 0.60 and nominal C-rate 0.20. The cycling exponent determines how rapidly loss grows with further cycling and how it develops before that point, while the loss at the reference point stays fixed. An equivalent full cycle expresses cumulative energy throughput in units of full cycles. The depth-slope multiplier changes the dependence on depth of discharge. Supplementary Section S3 gives the mappings.

The remaining parameters describe temperature, daily discharge duration, efficiency, differences in aging among modules, and the monetary penalty assigned to degradation when choosing a charging schedule. Manufacturing spread is the standard deviation of a positive multiplier applied to each module's aging losses, with mean multiplier one. Rack gradient adds temperature differences among modules as well as warming.

The chosen ranges and sampling weights help determine the ranking. Calendar-loss scale, cycling-loss ratio and degradation-price ratio have logarithmic weighting, giving equal weight to equal multiplicative changes; other continuous parameters have linear weighting, and the three discharge durations have equal weight. Some coefficients and operational settings are assumed rather than established by measurements. Their effects therefore describe the specified experiment.

Table 1. Parameters varied in the simulations, with their reference values, tested ranges and sampling weights. A ratio or multiplier multiplies the corresponding reference value, so a value of one leaves it unchanged. The cycling rate coefficient and the shape of the calendar-aging curve remain fixed in the main analysis.

| Parameter | Units | Reference | Lower limit | Upper limit | Weighting |
| --- | --- | --- | --- | --- | --- |
| Container temperature | °C | 25 | 20 | 30 | linear |
| Discharge duration | hours | 4 | 2 | 4 | equal over 2, 3, and 4 h |
| Rack gradient | °C | 5 | 1 | 9 | linear |
| Calendar-loss scale | ratio | 1 | 0.5 | 2 | log-uniform |
| Cycling-loss ratio at the reference condition | ratio | 1 | 0.5 | 2 | log-uniform |
| Cycling exponent | none | 1.12848 | 0.5 | 1.5 | linear |
| Cycling depth-slope multiplier | ratio | 1 | 0.5 | 1.25 | linear |
| Manufacturing spread | fraction | 0.02 | 0 | 0.2 | linear |
| Degradation-price ratio | ratio | 1 | 0.5 | 2 | log-uniform |
| Initial efficiency | fraction | 0.95 | 0.945 | 0.97 | linear |

SAGE selects a common daily charging and discharging schedule by following a separate reference module through time. It compares charging costs plus the value of predicted aging loss. Discharge uses the highest-price consecutive block that permits charging beforehand. The static scenario follows SAGE's rule that discharge must end by 21:00; the evolving scenario allows discharge until midnight, a declared deviation. Thus the scenario comparison changes both prices and the permitted discharge window. Revenue is discharged-energy income minus charging cost, accumulated until retirement or the simulation end, without discounting or inflation adjustment.

## 2.2 Simulation design and outcomes

We chose the combinations of the ten parameters with a scrambled Sobol sequence, a sampling scheme[67] that spreads the settings (points in parameter space) through the ranges of all ten parameters. The plan allowed up to 1,200 settings for fitting the emulators, which we call training settings, and kept a separate set of 60 settings, the holdouts, for checking their predictions. We first ran 600 training settings and all 60 holdouts in each price scenario, with the same ten parameter values and random seeds in both scenarios, which gave 1,320 fleet simulations. Before the runs, we checked that the settings were valid, that the holdouts were separate from the training settings, and that the fleet seeds differed from those of earlier designs. The sampling details and checks are given in Supplementary Section S1.

Our main measure is the average number of years a module serves within the 25-year simulation, which we call average service time, or average service for short. Survival analysis calls it the restricted mean survival time[68]. A module that retires after ten years counts ten years, and a module still operating when the simulation ends counts 25 years. We also report the fraction of modules still operating at 25 years. The fifth percentile of service time, the time by which the first 5% of modules have retired (25 years if fewer have retired by then), describes the modules that retire earliest, and it may be useful for warranty analysis[32, 33]. The standard deviation of service time describes how widely service times differ among modules. Both of these measures, like the average, use service times counted only up to 25 years. The two revenue measures are the average revenue earned before retirement or the end of the simulation, and the average over modules of each module's revenue divided by its years of service.

## 2.3 Estimating and checking sensitivities

We fit a separate Gaussian-process emulator for each outcome and price scenario. The emulators estimate the simulator's response between sampled settings—that is, at unmeasured points in parameter space—and quantify uncertainty in that estimate. Revenue is modeled after taking logarithms. Supplementary Section S5 documents the covariance, noise model, hyperparameter bounds, multiple starting points, stricter refits and optimizer stopping evidence.

To compare parameters expressed in different units, we express each parameter as a position between the lower and upper limits in Table 1, using its stated linear or logarithmic weighting. We then estimate how much an outcome changes for a small move in one parameter while holding the others fixed, and average the size of that response across settings. For discharge duration, we compare four-hour with two-hour operation. Because the fitted relationships are uncertain, we repeat this calculation for plausible relationships from the emulator. We average the magnitudes of these slopes across the sampled settings and the plausible relationships; Figure 1 reports this measure of influence. This calculation includes uncertainty about the response and can overstate a weak effect; the equations and the comparison using the mean predicted relationship alone are in Sections S6, S10 and S11.

At 60 withheld settings per scenario, we checked prediction error relative to the variation among simulator outcomes and coverage of predicted uncertainty intervals. These criteria were fixed before analysis, but the holdouts also governed whether more training runs were needed, so they are not an independent final test. We separately checked selected predicted changes with 710 additional fleets, retaining failed expectations. The protocols and complete prediction diagnostics are in Sections S5 and S14 and Table S12.

### 2.4 Illustrative comparisons

We examined three practical questions alongside the global ranking: whether calendar-aging curves with equal loss after one year can give different service lives; whether average service, early retirement and revenue point to the same priorities; and how assumed price schedules and discharge rules alter outcomes. The calendar-curve test used four prescribed combinations of aging and operating parameter values and 116 fleets, with paired modules, weather and prices. Its design and full results are in Sections S13 and S16 and Table S9. Additional tests of fewer-parameter emulators and uniform fleets are retained in Section S15.

## 3. RESULTS

### 3.1 Leading influences on average service

Calendar-loss magnitude, container temperature, the cycling exponent and cycling loss at the reference condition had the four largest estimated influences on average service, in that order in both price scenarios (Figure 1). Direct simulations at six selected combinations of parameters supported this leading group and its order. This agreement gives stronger grounds for examining these parameters first than for interpreting the detailed ordering of small effects. Full estimates and rank intervals for all ten parameters are retained in Table S11.

Figure 1 compares the size of the predicted response to small moves through each parameter's tested range. A longer bar means greater estimated influence over that range.

The bars are in years per full rescaled parameter range: a bar near 20 years summarizes the steepness of the response, not a predicted lifetime or a gain of 20 years from changing that parameter.

Calendar-loss magnitude had the largest influence over the chosen ranges. As a separate direct check, increasing calendar-loss scale from 0.5 to 2 reduced simulated average service by 19.0 to 20.8 years at four settings in each price scenario. Near the lower end, modules approached the 25-year observation limit, so this measure cannot describe their full eventual service life. The magnitude of this change depends on the factor-of-four test range; it is not a universal sensitivity of lithium iron phosphate batteries.

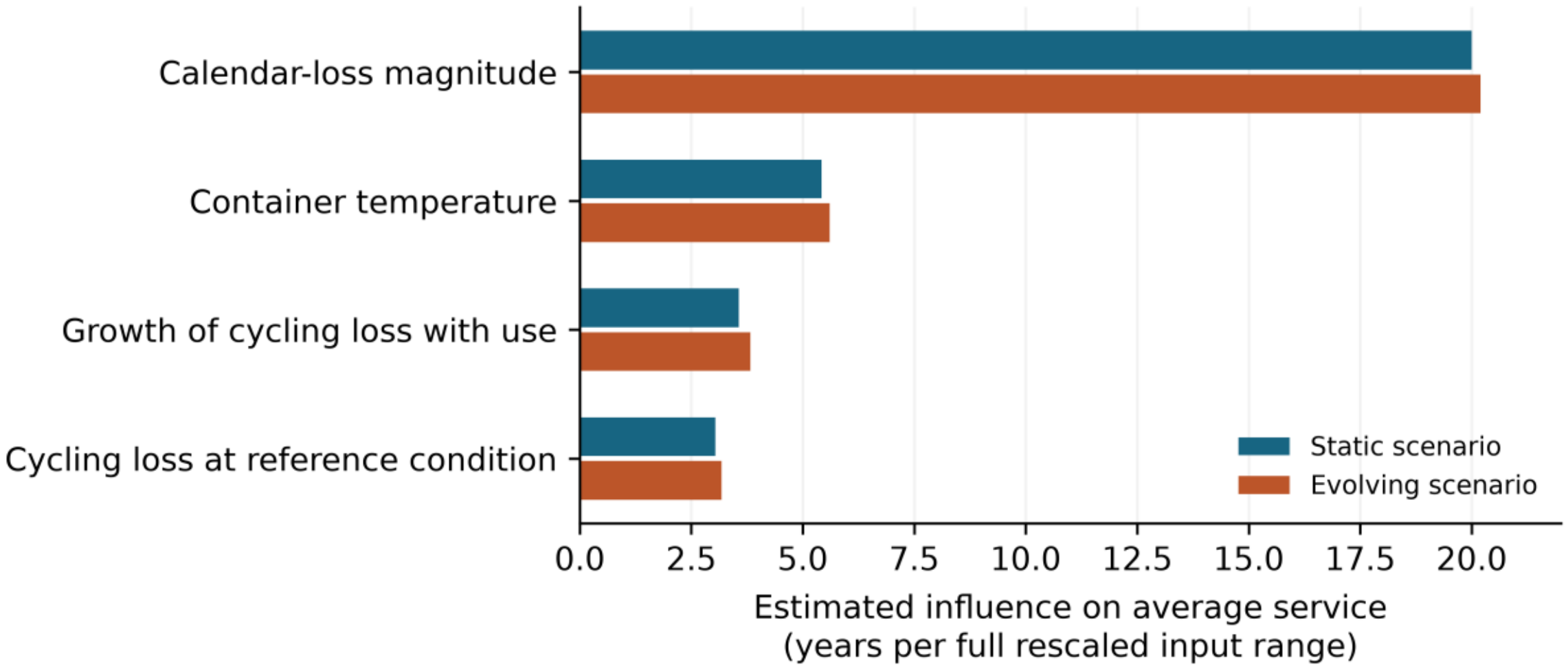

Figure 1. The four largest estimated influences on average service within 25 years, under the static and evolving scenarios. Values are averaged magnitudes of local slopes per full rescaled parameter range, including emulator uncertainty about those slopes (Section 2.3). They do not generally equal changes between the endpoints of a parameter range. The same four parameters also led the direct simulator checks at selected settings. Full rankings and the comparison with mean-prediction effects are in Table S11 and Figure S3.

The direct-change check is an important qualification. Simulated changes in average service fell inside the emulator's 90% intervals in 14 of 20 comparisons. In the other six they were below the intervals' lower limits, meaning that the emulator predicted larger changes than the simulator produced. Five concerned parameters with small estimated effects; one concerned the cycling exponent with static prices. Thus the checks support the leading group more consistently than every numerical effect size. Smaller effects are documented in the SI without being treated as reliable priorities.

### 3.2 Why the aging curve matters as well as its magnitude

Calendar-aging curves with the same loss after one year at a fixed temperature and state of charge need not give the same service life. At the reference configuration, changing the exponent that governs growth with time while preserving that one-year loss altered average service by several years. The changes were about as large as multiplying calendar loss at every age by the same factors (Figure 2). Measurements at one reference age therefore do not fully constrain a lifetime calculation; how loss develops at later ages also matters.

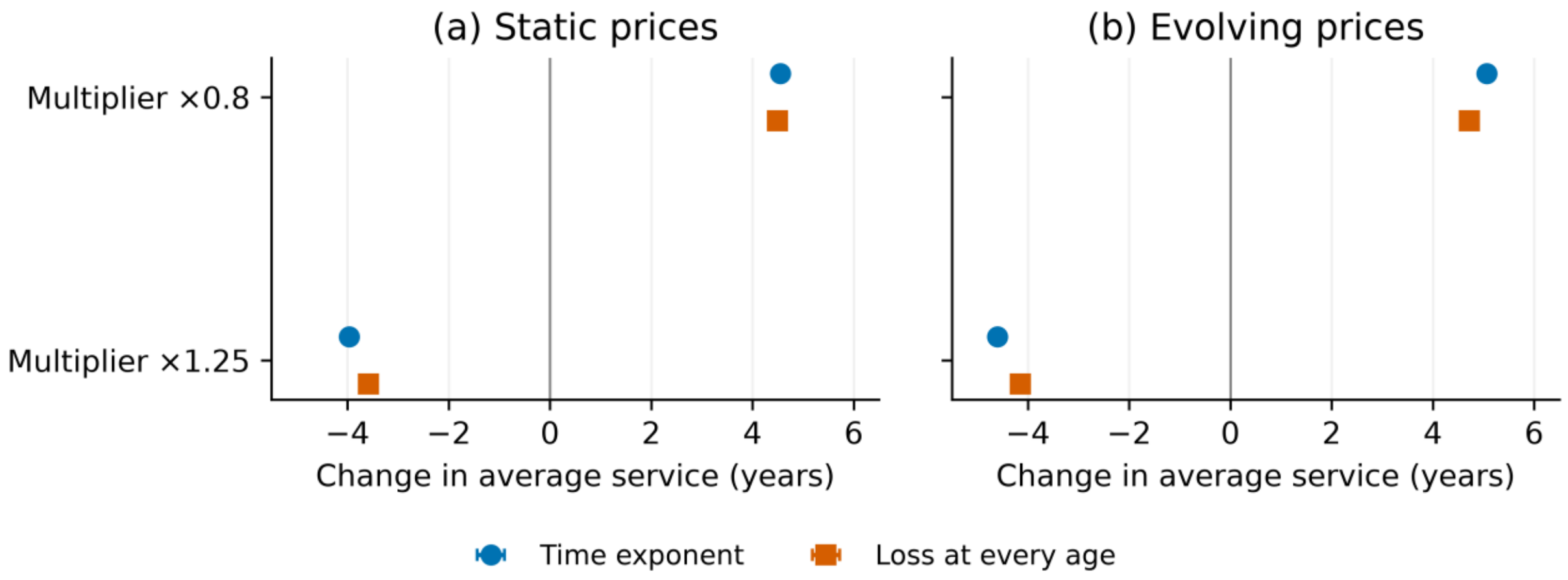

Figure 2. An example at the reference configuration: changing the time exponent of calendar aging while preserving loss after one year at fixed temperature and state of charge, compared with changing the magnitude of calendar loss at every age. The exponent or magnitude is multiplied by 0.8 or 1.25; circles and squares show the resulting change in average service from the unchanged curve. The container is at 25 °C and daily discharge lasts four hours. Error bars are 95% bootstrap intervals from resampling the paired modules, conditional on the fixed weather and price histories; they do not include uncertainty in the aging law. Figure S4 and Table S9 retain the other tested combinations of conditions.

This is a local illustration, not a new global ranking of calendar-curve coefficients. The other test configurations also changed aging and operating parameters together. All modules survived to 25 years in the coolest, lowest-loss configuration, so capped service time hid changes that remained visible in final capacity. Section S13 reports every comparison and the limits of what these tests establish.

### 3.3 The outcome determines the question to investigate

A parameter that is secondary for average service can matter more for early retirement. Manufacturing spread ranked seventh for average service but third for the time by which the first 5% of modules had retired, after calendar-loss scale and container temperature. Direct checks at three settings per price scenario were consistent with its estimated influence on that early-retirement measure. This is an example of why a warranty or replacement question requires a different outcome from fleet-average life; it does not establish a general third-place rank for manufacturing variation[31].

Discharge duration provides an operating example. At the same combinations of the other parameters, increasing daily discharge from two to four hours shortened the emulator's predicted average service by 1.74 years with static prices and 1.23 years with evolving prices, while increasing both revenue measures. The complete duration comparisons are in Table S7. The appropriate choice therefore depends on the desired service and revenue, not on a single lifetime ranking.

### 3.4 Price schedules and dispatch parameters as an illustration

Across the 600 paired training settings, the evolving scenario produced 0.498 more years of average service and $527,000 more lifetime revenue per module than the static scenario. These are outcomes of specified simulations, not forecasts. Prices differed in level, daily range and timing, and only the evolving scenario permitted discharge until midnight, so the differences cannot be attributed to any one change.

The dispatch parameter that sets the latest discharge hour mattered by itself. With evolving prices held fixed, allowing discharge until midnight rather than requiring it to finish by 21:00 raised mean revenue by 26% and lowered mean average service by 0.18 years. This example shows why assumed market conditions and dispatch parameters belong in a sensitivity study alongside aging coefficients. Table S13 and Figure S5 retain the full comparison. No predictive validity for a future price trajectory or actual project income is claimed.

## 4. DISCUSSION

The main contribution of this paper is a procedure for examining a battery model: declare the parameter ranges, vary parameters jointly (simultaneously), estimate how each outcome changes, and check selected sensitivities with additional simulations. Accurately predicting service time at individual settings does not by itself show that the model accurately predicts how much service time changes when a parameter changes, or which parameters have the greatest influence. Keeping the direct checks separate exposed overestimated changes that would not be apparent from a list of stable ranks.

The leading influences provide plausible starting questions for other battery studies. Calendar loss depends on time, cycling loss depends on use, and temperature enters the adopted aging laws; measuring their magnitudes and development is therefore a more broadly useful lesson than carrying over the numerical ranks. This study has not tested transfer to another chemistry, product or operating regime. An apparently dominant influence can also reflect a wide chosen range, while a tightly constrained parameter can rank low despite an important physical role. Measurement priorities require both sensitivity and knowledge of the uncertainty already present in each parameter.

The examples show why the intended use must guide the analysis. Average life, early retirement, and revenue address different questions. Matching loss at one age does not constrain its later evolution. A changing price schedule can alter operation and hence aging, but an illustrative schedule does not forecast a market. Each new application should repeat the analysis with its own aging evidence, parameter ranges, physical limits and operating objectives.

The smaller effects were harder to resolve and less consistently supported by direct checks. A small effect here does not establish that the parameter is negligible elsewhere. Identifying a leading group does not justify dropping the other parameters: four-parameter emulators failed the tested prediction requirements (Section S15).

Important limitations remain visible rather than being inferred from the full rankings. The emulator did not reliably predict variation in service time among modules, and some predictions of the fraction still operating lay outside zero to one. We do not use those outcomes for reliable rankings. Service is capped at 25 years; revenue changes were checked on the logarithmic scale rather than directly in dollars. The aging laws, the conversion from cell charge-capacity loss to system energy-capacity loss, and assumed coefficients require evidence for the battery and conditions to which a result would be applied. The SI retains the complete diagnostics and fitting history.

# 5. CONCLUSIONS

These worked examples show how fleet simulation, Gaussian-process emulation and direct checks can identify influential parameters and reveal where a sensitivity estimate is uncertain. Calendar-loss magnitude, temperature, and the amount and growth of cycling loss were the leading influences on average service in the tested model. These suggest useful questions for battery research, while their numerical ranks and effect sizes remain conditional on the adopted laws and ranges.

The accompanying examples show why aging growth over time, the choice between average service and early retirement, and the tradeoff between service and revenue deserve separate attention. The evolving duck-curve price schedule illustrates how assumed prices and dispatch can change the analysis; it is not a forecast. The smaller effects and detailed fitting results remain in the SI for inspection, without being promoted to general priorities for other systems.

## Supplementary Materials

The following supporting information can be downloaded at https://www.mdpi.com/article/doi/s1, Figure S1: Emulator predictions compared with simulator results at the 60 withheld settings in each price scenario; Figure S2: Simulated mean service within 25 years against each leading parameter; Table S1: Meaning and basis of the ten parameter ranges; Table S2: Designs and responses in the studies discussed in the main literature review; Table S3: Effects on fifth-percentile service time; Table S4: Effects on the fraction of modules still operating at 25 years; Table S5: Effects on mean revenue; Table S6: Effects on revenue per service year; Table S7: Predicted outcomes for different discharge durations; Table S8: Effects calculated from the mean prediction alone; Table S9: Parameter values at the four settings of the calendar-aging and identical-module tests; Table S10: Effects measured by additional SAGE runs compared with emulator estimates. Table S11: Complete effects and ranks for average service; Table S12: Complete prediction diagnostics; Table S13: Paired price-scenario outcomes; Figures S3 to S5: Full effect, calendar-curve and scenario comparisons. Sections S1 to S17 describe the simulator, the simulation design, the fitting and the additional checks.

## Author Contributions

Conceptualization, S.J.H. and M.M.N.; methodology, S.J.H. and M.M.N.; software, S.J.H.; validation, S.J.H.; formal analysis, S.J.H.; investigation, S.J.H.; writing—original draft preparation, S.J.H.; writing—review and editing, S.J.H. and M.M.N.; supervision, S.J.H.; funding acquisition, S.J.H. All authors have read and agreed to the published version of the manuscript.

## Funding

This material is based upon work supported by the U.S. Department of Energy, Office of Electricity (OE), Energy Storage Division.

## Data Availability Statement

The analysis code is available at https://github.com/Steve-Harris-LBL/SAGE-sensitivity and archived at Zenodo (DOI 10.5281/zenodo.25434852). The simulated fleets, fitted emulators, scores and check records of both price scenarios are archived at Zenodo (DOI 10.5281/zenodo.25434977). The simulator is SAGE v1.0.0 (DOI 10.5281/zenodo.25431387). Hourly records of individual modules were not kept; the runs are seeded, and the archived code regenerates them. Supplementary Section S9 describes which records give which results.

## Acknowledgments

During the preparation of this manuscript and study, the authors used Claude and Claude Code (Anthropic) and ChatGPT and Codex (OpenAI) for drafting and editing text, for writing and checking analysis code, for drawing figures, and for verifying reported numbers against the simulation records. They used Undermind for literature search. The authors have reviewed and edited the output and take full responsibility for the content of this publication.

## Conflicts of Interest

The authors declare no conflicts of interest.

# Supplementary information for Sensitivity Analysis of Grid-Battery Service Life and Revenue: A Demonstration with SAGE

Marcus M. Noack and Stephen J. Harris

This supplement explains how the simulations were designed, how service and revenue were measured, and how the statistical approximations were fitted and checked. A parameter is a quantity in the simulator whose value is set before a run, such as the container temperature, and a setting is one combination of parameter values, which is one point in the parameter space. An outcome, also called a response, is a result such as service time or revenue, and an effect describes how much an outcome changes when one parameter varies and the others stay fixed. The reported effect statistics summarize the sizes of these changes across selected settings, and Section S6 gives the exact calculations. An emulator is a statistical model fitted to simulator runs to estimate outcomes at other settings; here each emulator is a Gaussian process, which also estimates the uncertainty of those predictions.

A module is one simulated storage system, not an individual cell, and a fleet contains 100 modules that share one history, a simulated record of weather and electricity prices. Training runs are the simulations used to fit the emulator, and a holdout is a simulated setting withheld from fitting and used to check predictions. Repeated runs made with new randomly generated modules or histories are called replicates, and a seed initializes a random-number generator so that those random choices can be reproduced. The mathematical definitions below keep the formal terminology used in the tables and code.

## S1. Simulator and simulation design

SAGE, Synthetic Aging for a Grid Environment, simulates a fleet of modules, each representing the same 1,000 kW, 6,100 kWh hardware with a reference container temperature of 25 °C. The 6,100 kWh is the installed energy a module needs so that it can still discharge at rated power for four hours at the retirement state of health of 0.80 (main Section 2.1). The adopted aging laws of Gasper et al. describe charge-capacity loss for Sony/Murata lithium iron phosphate cells. SAGE applies the same fractional loss to energy capacity and measures cycling by energy throughput, the total energy charged and discharged. State of health is the remaining energy capacity as a fraction of its initial value, so retirement at state of health 0.80 refers to the modeled remaining energy capacity. Applying charge-capacity loss to energy capacity in this way is an assumption, and it does not establish that measured charge loss and energy loss are equivalent. The charging scheduler uses electricity cost and the predicted loss from calendar and cycling aging. Executed notebooks, parameters and initialization records identify each run, and the companion model paper is reference S1.

The aging formulation is from Gasper, Collath, Hesse, Jossen, and Smith, Machine-Learning Assisted Identification of Accurate Battery Lifetime Models with Uncertainty, Journal of The Electrochemical Society 169 (2022), 080518, DOI 10.1149/1945-7111/ac86a8. The SimSES source archive deposited by Collath, Gasper, Jossen, Smith, and Hesse, DOI 10.14459/2021mp1633017, supplies the calendar continuation rule that keeps accumulated loss unchanged when it exceeds the limiting loss on the curve for the current temperature and state of charge. State of charge is the amount of charge the module happens to hold at the moment, as a fraction of a full charge. A module that can hold 100 coulombs and holds 90 is at 90% state of charge. Capacity is the amount of energy a module can hold if its state of charge is 100%; in this supplement, as in the model paper, capacity means this energy capacity. SAGE adds external scale factors and operating-history conventions; retaining the source functional forms does not establish their validity for a field system.

In the static price scenario the daily pattern of high and low prices stays fixed. The evolving scenario assumes a price pattern in which the evening peak in prices moves to later hours as the years pass, so prices fall from midday to early evening and rise late in the evening. In the evolving-price runs, discharge may continue until midnight, while SAGE requires it to end by 21:00 (main Section 2.1). All service-time, revenue and sensitivity results are conditional on the specified price schedules and simulator assumptions. The ten parameters, listed in main Table 1, concern temperature, discharge duration, differences among modules, efficiency, aging-law coefficients and the monetary penalty assigned to degradation. A scrambled Sobol sequence spreads the training settings through their ranges, and of up to 1,200 planned training settings the first 600 were run; a separate sequence provides 60 holdouts. Each combination of battery and operating parameters is simulated with both price scenarios using the same fleet seed, giving 660 settings per scenario and 1,320 fleet simulations in the first block.

Separate random-number streams, sequences of random values generated independently for different tasks, are used for different purposes, so changing one part of a simulation need not change the others. The fleet seeds are distinct and were checked against the seeds of eleven earlier simulation designs, and data from earlier simulations are not used in the current fitting or holdout checks. We scale each parameter from zero at its lower bound to one at its upper bound, with logarithmic mapping where specified. Each scaled parameter is a coordinate, the full set of allowed combinations is called the unit cube, and normalized parameter values in what follows are these scaled coordinates, not values in the original physical units. The smallest distance in these coordinates between any holdout and any of the 1,200 planned training settings is 0.227, above the exclusion threshold of 0.01 used before the runs; for the 600 settings that were run it is 0.370.

Before starting the simulations, we checked that the reference parameters reproduced the calibrated parameter set and that every planned setting could be mapped into the simulator with both price scenarios. The checks also confirmed that paired scenarios differed only in the price model, that seeds and holdouts were distinct as intended, and that the parameter ranges had not changed. We also tested the first training and holdout settings in both scenarios with four small test fleets of five modules each. At every sampled setting, the energy a module could still supply to the grid when it reached retirement exceeded the energy of its scheduled daily discharge, although this check does not establish that every hourly charging or dispatch decision is feasible.

Each discharge duration occurs at 200 of the 600 training settings. The 600-point Sobol block spreads points through the domain but lacks the exact balance of a block whose size is a power of two, and we retained the planned counts. The 60 holdouts per scenario are enough to apply the stated criteria, but the estimated interval coverage remains imprecise and does not establish accuracy at every location in the parameter domain.

# S2. Measuring service time and revenue

Capped service time is the number of years a module operates before retirement or the end of the 25-year simulation, whichever comes first, and mean service time, which the main text calls average service time, is the average of those times. Survival analysis calls it the restricted mean survival time (reference S2). A module still operating at 25 years contributes 25 years to this mean, and its later retirement is unknown; this incomplete observation of eventual retirement is called censoring. We report the fraction still operating to show how many retirement times remain unobserved.

The fifth percentile is the service time below which the lowest 5% of values lie, so it describes early retirement, and the standard deviation measures how widely service times differ among modules; both use times capped at 25 years. The median, the midpoint of the distribution, is also stored, with indicators of whether the median and fifth-percentile retirement times were observed before the simulation ended, but it is not fitted by an emulator. Revenue is accumulated to retirement or the end of the simulation and averaged over modules. Revenue per service year is calculated for each module first and then averaged, so it is not total fleet revenue divided by total fleet service time.

Each fleet contains 100 modules sharing one realization of weather and prices. For every outcome we estimate a sampling variance, which describes how the estimated fleet outcome would vary if a different set of modules were sampled in that history (a variance expresses variation in squared units of the outcome). It does not separately measure variability between realizations of weather or prices.

For a mean, the estimated sampling variance is the sample variance among the 100 modules divided by 100, and for the operating fraction $p$ it is $p(1 - p)/100$. For the median, fifth percentile and standard deviation, we estimate the variance by bootstrap resampling, repeatedly drawing a new sample with replacement from the same 100 modules; we use 1,000 resamples and retain their seed. Quantiles are cutoffs corresponding to specified fractions of the sorted service times, such as the fifth percentile and the median, and when a cutoff falls between two observed values we use a value proportionally between them, called linear interpolation. The sample standard deviation uses denominator 99. During emulator fitting these estimated variances are treated as fixed, without propagating the uncertainty in the variance estimates themselves.

## S3. Pairing and mapped parameters

Static and evolving runs use the same parameter setting and fleet seed, so within each pair the module identities, rack positions and standard-normal quality draws are identical. A draw is a randomly sampled value, and standard normal means a normal distribution with mean zero and standard deviation one. Let $Z$ be that standard-normal draw, $\sigma$ the varied manufacturing spread and $s = \text{sqrt}(\log(1 + \sigma^2))$. The code sets module quality $\varphi = \exp(s^2/2 + sZ)$, and its inverse $1/\varphi$, a positive multiplier with mean one and standard deviation $\sigma$, multiplies each complete aging-loss curve (Equation S8). Thus $\sigma$ determines how much aging differs among modules while their mean multiplier stays one; it is not a physical dimension or a measured manufacturing tolerance. Rack position is a separate uniform draw between zero and one. The same draws are reused when a parameter changes, which preserves the intended pairing.

Calendar-loss scale multiplies the complete adopted calendar law, leaving its fitted shape unchanged. The degradation-price ratio multiplies the calibrated reference price; that price is not recalibrated at each setting.

At constant depth of discharge and cycling rate, the source long-term cycling curve is $q = (|a0 + a1\ D + a2 \exp(D^2\ C^3)|\ F)^\beta$. Here $q$ is fractional capacity loss, $D$ is depth of discharge, $C$ is the nominal C-rate expressed in reciprocal hours, and $F$ is accumulated equivalent full cycles. SAGE

uses its energy-throughput proxy for F and updates the loss in finite steps as cycling conditions change. The expression for fixed cycling conditions is used only to define the reference condition at which the curves are matched, and does not replace the update used when conditions change.

Let $D^* = 0.60$, $C^* = 0.20$, $F^* = 1,000$, and $a_* = a0 + a1\, D^* + a2 \exp(D^{*2} C^{*3})$ for the source coefficients. The parameter-mapping code sets $a1' = sD\, a1$ and $a2' = a2$, where $sD$ is the depth-slope multiplier. It then sets $a0' = a_* - a1' D^* - a2' \exp(D^{*2} C^{*3})$, and the external cycling scale to $s_{cyc} = r_{cyc} (a_* F^*)^{(\beta 0 - \beta)}$. Here rcyc is the cycling-loss ratio at the reference condition and $\beta 0$ is the source exponent. Thus $s_{cyc} (a_* F^*)^{\beta} = r_{cyc} (a_* F^*)^{\beta 0}$. Varying $\beta$ changes the curve below and above the reference condition. The common scale also multiplies the separate break-in component, which never activated in these simulations.

We kept the cycling rate multiplier at one because an earlier pilot study and inspection of the source rate term suggested a weak dependence over the chosen range. The pilot used a different calendar law, hardware size, scheduling objective and simulated duration, so it motivated this design choice but does not demonstrate that rate dependence is negligible in the present model.

Beginning-of-life charge and discharge efficiencies vary together on fixed 6,100 kWh hardware, and their end-of-life values are 0.0333 lower. The rated temperature rise is 2 °C times $(1/\eta - 1)/(1/0.95 - 1)$, where $\eta$ is the varied beginning-of-life efficiency, which keeps the assumed conversion of generated heat to temperature rise while accounting for the changed efficiency. Among the settings checked before the runs, the smallest excess of available discharge energy over requested energy is 4.12 kWh. That is the minimum among the checked settings, not necessarily among all allowed combinations, and it does not guarantee that every hourly schedule can be executed.

## S4. Basis and interpretation of the ranges

The ranges were fixed before the simulations started. They define an illustrative stress test around a reference configuration, not confidence intervals estimated from cell-aging data or distributions fitted to commercial fleets, and their purpose is to show which parameters most affect the simulator for these chosen conditions. Table S1 explains the operational meaning of each range and the scientific interpretation it permits.

Multipliers from 0.5 to 2 allow a factor-of-two decrease or increase from the reference, and logarithmic weighting treats reciprocal changes symmetrically. The temperature ranges include operating and rack conditions below and above the reference, and the three discharge durations are compared on unchanged hardware. The exponent range includes slower-than-linear through faster-than-linear growth while keeping the cycling loss at the reference condition fixed. The efficiency bounds were checked for discharge-energy feasibility with the hardware kept fixed (Section S3). Linear weighting of the remaining parameters is a declared experimental choice. These choices do not make the resulting ranking intrinsic to a mechanism or independent of the ranges and their weighting.

Table S1. Meaning and basis of the ten parameter ranges. The bounds define the experiment; they are not measured distributions of battery systems.

| Parameter and range | Basis | Interpretation |
| --- | --- | --- |
| Container temperature, 20 to 30 °C | Operating stress test around the reference | Compares cooler and warmer container control around 25 °C; the bounds are not an estimated population interval. |
| Discharge duration, 2, 3, or 4 h | Alternative discharge commitments | Compares two-, three- and four-hour discharge on identical 6,100 kWh hardware, without resizing to equalize outcomes. |
| Rack gradient, 1 to 9 °C | Thermal heterogeneity stress test | Includes gradients below and above the 5 °C reference to test differences among rack positions; it does not fit a field distribution. |
| Calendar-loss scale, 0.5 to 2 | Proportional aging stress test | Tests half to twice the source loss magnitude; curve shape is unchanged. |
| Cycling-loss ratio at the reference condition, 0.5 to 2 | Aging stress test at the reference condition | Tests half to twice the cycling loss at the reference condition; these bounds are not estimated from differences between cell products. |
| Cycling exponent, 0.5 to 1.5 | Curve growth stress test | Includes slower-than-linear and faster-than-linear growth with accumulated use while the loss at the reference condition is kept fixed. |
| Cycling depth-slope multiplier, 0.5 to 1.25 | Depth dependence stress test | Tests weaker and stronger depth dependence using the source-preserving mapping. The asymmetric limits are declared perturbations, not statistical bounds. |
| Manufacturing spread, 0 to 0.2 | Heterogeneity stress test | Varies the standard deviation of a mean-one, positive aging-loss multiplier from zero to 0.2. It is not the standard deviation of retirement time or a measured product tolerance. |
| Degradation-price ratio, 0.5 to 2 | Dispatch valuation stress test | Tests half to twice the reference degradation penalty without recalibration. |
| Initial efficiency of charging and discharging, 0.945 to 0.97 | Fixed hardware efficiency test | Varies charging and discharging losses together while keeping energy capacity fixed and rescaling thermal rise. The checks before the runs included discharge-energy margins, not every hourly decision. |
| Cycling rate-coefficient multiplier, fixed at 1 | Kept fixed after prior evidence review | The fitted rate coefficient is unchanged; keeping it fixed is based on evidence from an earlier model, not on a test in the current model. |

Table S2 summarizes designs and responses in the studies discussed in main Section 1.1. These studies differ in their responses and designs, which limits direct comparison of their rankings.

Table S2. Designs and responses in the studies discussed in the main literature review.

| Study | Design detail | Relation to this study |
| --- | --- | --- |
| Janse van Rensburg et al. | Fifty cell-model parameters reduced to eight for variance-based analysis. | The response concerns cell-model parameter identification. |
| Gao et al. | Sixteen aging-related parameters ranked using Latin hypercube sampling and partial correlations. | The response concerns an electrochemical cell model. |
| Triantafyllidis et al. | A three-parameter model, with one hundred training runs and four hundred test runs. | The emulator predicts cell-model responses. It does not predict fleet retirement times. |
| Reniers et al. | Three battery models compared during dispatch over one year. | The comparison changes the degradation model. This study varies the aging parameters of one model together. |
| Reniers and Howey | A megawatt-hour system represented by electrochemical models for thousands of cells. | Design alternatives are compared individually. |
| Campana et al. | Weather and electricity-price components plus seven other parameters varied in a Monte Carlo analysis. | The sensitivity concerns a techno-economic model with a simplified battery representation. |
| Our earlier active-learning studies, in which each new cell test was chosen from earlier results | A four-dimensional operating space sampled with 48 cells. | The models estimate remaining energy and its variation from measurements rather than from simulator runs. |
| Zhang et al. | A Gaussian process whose noise varies with the setting emulates a fish-population simulator with random components; batches of runs are chosen by sequential design. | This provides a methodological precedent for emulation and sensitivity analysis of a simulator with random components. |
| Beck and Guillas; Marrel et al. | Studies of tsunami and hydrogeological models develop sequential design and Gaussian-process sensitivity indices. | The methods predate their application to the battery questions considered here. |

## S5. Fitting the emulators and deciding whether more runs are needed

Fitting began after the first simulation block was complete in both price scenarios. Observation-noise variance is the scatter allowed around the emulator's fitted relationship. For the mean, fifth percentile and standard deviation of service time it is the estimated module-sampling variance plus a fitted constant, and for the fraction still operating and the two revenue outcomes it is a fitted constant alone. The refit archive stores all 78 fitted models, 12 final models, 60 cross-validation models and six models comparing the noise assumptions, together with their starting and final hyperparameters, objective values, stopping messages and predictions. The original archive retains only the 18 final and noise-comparison model objects.

In the unit cube of Section S1, the three discharge durations map to 0, 0.5 and 1, and logarithmically weighted parameters are mapped using logarithms. Each emulator uses gpCAM's Matérn-3/2 covariance, the rule that relates predictions at different settings. It describes correlation as a function of the separation between settings (stationary), with a separate correlation length for each parameter (anisotropic), and shorter correlation lengths permit more rapid change. Its hyperparameters, the quantities fitted in the statistical model as distinct from the simulator parameters, are the signal variance, which sets the size of variation in the response, a correlation length for each parameter, and a constant noise variance. The two revenue outcomes use LogGPOptimizer, which fits the natural logarithm of the response and returns predictions on the original scale, while the other outcomes use GPOptimizer on their original scales. L-BFGS-B, a numerical optimization algorithm, searches for the hyperparameters that maximize the likelihood, a statistical fit score. We run it from three initial hyperparameter sets, called starts, for each final model, and an iteration is one step in this search; the original fits allowed 150 iterations per start and the refits 1,000. Cross-validation uses one start per fit.

Two stopping tests determine when fitting ends. The relative-improvement test stops a search when further changes in the likelihood are small. The projected-gradient test checks whether a small allowed change in the fitted hyperparameters could still improve the objective, accounting for the hyperparameter bounds, the lower and upper values allowed for each fitted hyperparameter. The original fits used a tolerance of $10^{-4}$ for both tests, while the refits use $10^{-12}$ for relative improvement and $10^{-7}$ for the projected gradient, with a limit of 1,000 iterations. A stop on relative improvement does not imply that the gradient test was satisfied. The start with the highest recorded likelihood supplies the final model.

On the fitted response scale, the bounds are 0.001 to 100 for the signal variance, 0.02 to 10 for each correlation length, and $10^{-6}$ to 1 for the constant noise variance. Six additional fits test a constant noise alone for the three outcomes of capped service time. With static and evolving prices, their holdout errors were 0.064 and 0.065 for mean service time, 0.137 and 0.135 for the fifth percentile of service time, and 0.285 and 0.274 for the standard deviation of service time. Every pass or fail result in Table S12 stays the same with this alternative, which does not replace the planned noise model.

The 60 holdouts are not used to fit the hyperparameters. Before analysis, we required 85% to 99% of the simulator outcomes at these holdouts to fall inside the corresponding nominal 95% intervals predicted by the emulators. Normalized root-mean-square error is the root-mean-square difference between predictions and simulator values divided by the standard deviation of the 60 holdout outcomes. It must be below 0.15 for mean service time and the log-revenue outcomes, and below 0.25 for the fifth percentile, standard deviation and fraction still operating. If mean service time failed either criterion with 600 training settings, the plan required increasing that scenario's training set to 1,200, and any further block would require a new decision recorded before its runs started. Because the holdouts determine whether more runs are needed, they are part of the study's stopping rule, not an independent final test unaffected by study decisions.

Prediction uncertainty has two components, the uncertainty in the fitted relationship, called latent posterior variance, and the residual scatter represented by the noise model. For the three outcomes of capped service time we also include the holdout's estimated module-sampling variance. A predictive interval is a range of simulator outcomes to which the emulator assigns a stated probability at a specified parameter setting and assumed price scenario. A nominal 95% predictive interval extends 1.959964 predictive standard deviations above and below the mean on the fitted scale. Coverage is the fraction of simulator outcomes falling inside their corresponding predictive intervals. Revenue errors use natural logarithms, and interval endpoints are exponentiated when checking coverage on the dollar scale. The fitted noise constant does not separately identify weather variability.

We made the stricter refit because the original fits were much shorter, using 5 to 66 iterations for the final models. In eight models their two best starts differed by more than one likelihood unit, by 1.3 to 104 units, and both revenue-per-service-year models ended with all ten correlation lengths equal to three significant figures. The retained final fits of the refit used 73 to 1,000 iterations. For the six models of mean service time, the fifth percentile and the standard deviation, every start stopped because further relative improvement was small, and the two best starts agreed to within $10^{-8}$ log-likelihood units. In three of these service-time models one start ended 75 to 81 likelihood units below the other two, and selecting the best start avoided that poorer solution. For the other six models the two best starts agreed within 0.3 units, but six of 18 starts reached the iteration limit: two for the static operating fraction, one for evolving mean revenue and three for the evolving operating fraction, including its retained start. The continuation check below reports the searches that reached the refit's iteration limit.

The refitted signal variances did not reach a fitting bound. In the four models of the mean and fifth percentile of service time they lay between 29 and 43, against an upper bound of 100, while the original fits had placed them within 0.4% of that bound. Some correlation lengths did reach their upper bounds: initial efficiency in all 12 final models, the degradation-price ratio in 10, the cycling depth-slope multiplier in nine, manufacturing spread in one and rack gradient in one. A correlation length at its upper bound does not by itself show that an outcome depends linearly on a parameter. The fitted noise constant reached its lower bound in the six models that include measured sampling variance, and in the evolving models of mean revenue and operating fraction.

In five-fold cross-validation we divide the training settings into five groups and predict each group with a model fitted to the other four. With static and evolving prices, the combined predictions give normalized errors of 0.078 and 0.079 for mean service time, 0.124 and 0.121 for the fifth percentile of service time, and 0.276 and 0.265 for the standard deviation of service time. The corresponding errors are 0.070 and 0.066 for log mean revenue, 0.236 and 0.217 for the operating fraction, and 0.105 and 0.068 for log revenue per service year, and coverage ranges from 0.902 to 0.955. These checks were additional to the planned acceptance criteria. Applying the same thresholds gives the same pass or fail results as the holdouts, although before refitting the static operating-fraction error of 0.273 would have exceeded the limit. The standard-deviation models also predict negative values at 6 static and 8 evolving holdouts, which are impossible for a standard deviation and give a further reason not to use those rankings.

The evidence that the original fits had stopped early came from an additional check made after them. We continued six models from their saved hyperparameters with the same bounds, a function tolerance of $10^{-12}$ and at most 250 more iterations. The log-likelihood increased by 12 and 15 units for the mean-service-time models and by 248 and 360 units for the revenue-per-service-year models, and the holdout error fell in all six. Three of the six searches, including the one that gained 360 units, were still improving when they reached the 250-iteration limit. We then repeated the full set of fits with the stricter rule, and these three models gained 0.6 to 1.7 units more than in this check.

Refitting increased the retained log-likelihood by 0.6 to 360.8 units in the 12 final models. It changed one holdout result: with evolving prices, the original fit of log mean revenue had a holdout coverage of 1.000, above the upper limit of 0.99, and the refit met both criteria. The six leading mean-service-time effects changed by less than 1% and kept their order in both scenarios, while the effects of the degradation-price ratio, the cycling depth-slope multiplier and the initial efficiency fell by 11% to 29%. Manufacturing spread changed by less than 3% and was ranked seventh with static prices. The original fits and tables remain in the archive described in Section S9.

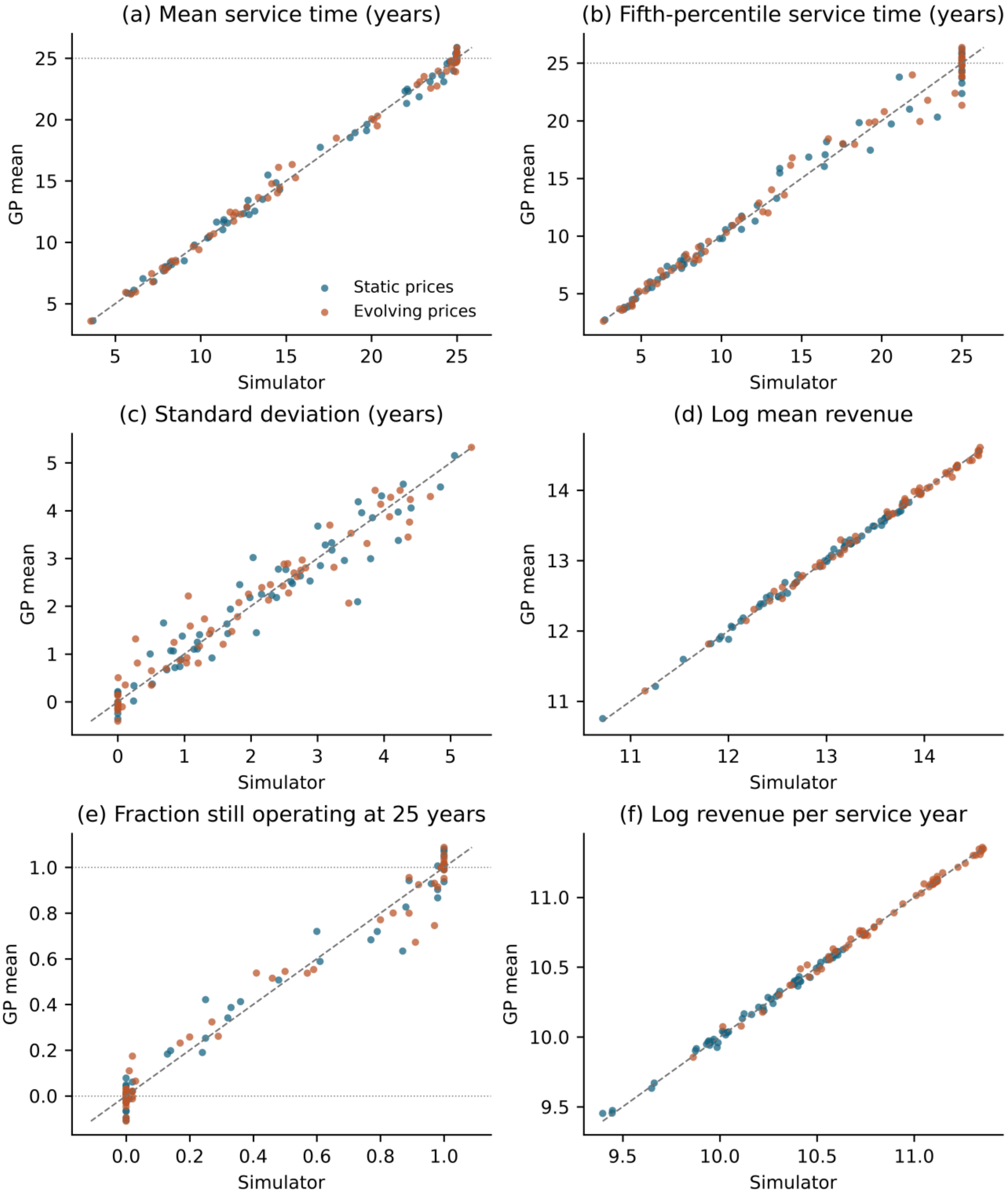

(a) Mean service time (years)
GP mean
25
20
15
10
5
5 10 15 20 25
Simulator
Static prices
Evolving prices

(b) Fifth-percentile service time (years)
GP mean
25
20
15
10
5
5 10 15 20 25
Simulator

(c) Standard deviation (years)
GP mean
5
4
3
2
1
0
0 1 2 3 4 5
Simulator

(d) Log mean revenue
GP mean
14
13
12
11
11 12 13 14
Simulator

(e) Fraction still operating at 25 years
GP mean
1.0
0.8
0.6
0.4
0.2
0.0
0.0 0.2 0.4 0.6 0.8 1.0
Simulator

(f) Log revenue per service year
GP mean
11.0
10.5
10.0
9.5
9.5 10.0 10.5 11.0
Simulator

Figure S1. Emulator predictions compared with simulator results at the 60 withheld settings in each price scenario: (a) mean service time; (b) fifth-percentile service time; (c) standard deviation of service time among modules; (d) log mean revenue; (e) fraction still operating at 25 years; (f) log revenue per service year. GP mean is the Gaussian-process emulator's mean prediction. The dashed line marks exact agreement and dotted lines mark physical limits. Revenue values use natural logarithms, as in the fitting. These plots show how well the emulator predicts outcomes, not the estimated change caused by varying a parameter.

Finally, we continued the six optimizer searches that had reached 1,000 iterations, allowing at most 3,000 further iterations with the data, objective, covariance, noise treatment, hyperparameter bounds and tolerances unchanged, and used four searches that had already stopped as controls. All six searches then stopped because the relative improvement in the objective was small, although their projected gradients remained above tolerance, and the ranks and holdout pass or fail results stayed the same. Two revenue-per-service-year controls continued improving, and the evolving log-revenue control stopped after three iterations but improved by $2 \times 10^{-6}$ units, more than the $10^{-6}$ we allowed. These results were contrary to our expectation that every control would stop within five iterations with negligible improvement, but the effects of the controls changed by at most 1.1%. The operating-fraction models still predicted values outside zero to one. Four of the five expectations recorded before this check were confirmed. Further fitting therefore changed the reported effects little and left the ranks and pass or fail results unchanged, but it did not satisfy the gradient stopping test or prevent predictions outside the possible physical ranges.

We do not use an emulator that fails the planned prediction criteria as evidence for a parameter ranking, and we do not change its criteria after inspecting the results; its records are retained to show what failed.

## S6. Calculating effects and ranking parameters

For each continuously variable parameter, we estimate the change in the response caused by a small change in that parameter while keeping the others fixed, and dividing by the separation in scaled parameter values gives a finite-difference slope. We take its absolute value, average across settings, and repeat the calculation for each response relationship sampled from the fitted emulator. These samples, called posterior draws, describe relationships compatible with the model after fitting. Within each draw all parameters are evaluated with the same sampled relationship, so their effects can be ranked consistently. For duration we instead compare its permitted two- and four-hour values.

The posterior mean is the emulator's average prediction at a setting, and one effect summary uses slopes calculated from this mean alone. The main summary, the posterior expected absolute effect, averages absolute slopes over the sampled response relationships and therefore includes the uncertainty in those slopes, so its exact expectation at identical settings cannot be smaller than the first summary. Table S8 reports the calculation from the mean prediction for comparison. Variation across settings is distinct from uncertainty in the average effect over those settings.

We compare the price scenarios using matched simulator runs, because subtracting predictions from two separately fitted emulators would require assumptions about how their errors are related. Such differences are retained only for inspection unless separately checked.

The main summary uses 128 scrambled-Sobol settings and 200 jointly sampled response relationships. For a continuous parameter we evaluate points 0.01 below and above its scaled value, limited to the allowed range, and divide the response difference by their actual separation, with logarithmically weighted parameters in their logarithmic scaling. For duration we use four-hour minus two-hour predictions. Each draw gives an average absolute effect for every parameter, averaging over draws gives the reported effect, and ranking within each draw gives the rank distribution. For each parameter, the central 90% rank interval is the range from the empirical fifth to the 95th percentile of its ranks in all draws, using inverted cumulative-distribution quantiles, which select the smallest observed rank whose cumulative proportion reaches the requested percentile. Exact ties share their average rank. These intervals are calculated with the fitted hyperparameters and the chosen parameter distribution kept fixed, and they do not quantify how results from laboratory cells apply to another battery.

The point rank, a single rank rather than an interval, orders the reported effects and need not equal the average or median rank in all draws. The draws use the latent response covariance, without observation noise, and we symmetrize that covariance and add $10^{-10}$ to its diagonal before Cholesky decomposition, the matrix factorization used to generate correlated response draws, to avoid numerical failures. Revenue draws are exponentiated before differences are taken. The seeds are 20260930 for evaluation settings and 20260936 for normal draws. An additional check of the two mean-service-time models varied the differencing step between 0.0025 and 0.05, the settings, the draw counts and the seeds. Effects changed by at most 6.2% for the refit and 5.9% for the original fits, and the refit's point ranks and rank intervals stayed the same. This numerical check applied only to mean service time.

Table S3. Posterior expected absolute effects on fifth-percentile capped service time in years, with point ranks and central 90% rank intervals. Definitions and conditional uncertainty are given in Section S6. Values are from the strict refit.

| Parameter | Static effect | Static rank [interval] | Evolving effect | Evolving rank [interval] |
| --- | --- | --- | --- | --- |
| Calendar-loss scale | 21.7 | 1 [1, 1] | 22.0 | 1 [1, 1] |
| Container temperature | 5.55 | 2 [2, 2] | 5.83 | 2 [2, 2] |
| Manufacturing spread | 4.35 | 3 [3, 3] | 4.20 | 3 [3, 4] |
| Cycling exponent | 3.69 | 4 [4, 5] | 3.97 | 4 [3, 4] |
| Cycling-loss ratio at the reference condition | 3.23 | 5 [5, 6] | 3.30 | 5 [5, 6] |
| Rack gradient | 3.18 | 6 [5, 6] | 3.30 | 6 [5, 6] |
| Discharge duration | 2.85 | 7 [7, 7] | 2.53 | 7 [7, 7] |
| Degradation-price ratio | 1.00 | 8 [8, 8] | 0.648 | 9 [8, 10] |
| Cycling depth-slope multiplier | 0.676 | 9 [9, 10] | 0.682 | 8 [8, 10] |
| Initial efficiency | 0.647 | 10 [9, 10] | 0.620 | 10 [8, 10] |

Table S4. Effects on the fraction of modules still operating at 25 years, with point ranks and central 90% rank intervals. The calculation is defined in Section S6. Although these models passed the holdout criteria, some predictions fell outside zero to one; these rankings are provided for inspection rather than as established sensitivities. Values use the strict refit.

| Parameter | Static effect | Static rank [interval] | Evolving effect | Evolving rank [interval] |
| --- | --- | --- | --- | --- |
| Calendar-loss scale | 1.55 | 1 [1, 1] | 1.54 | 1 [1, 1] |
| Cycling exponent | 0.490 | 2 [2, 3] | 0.497 | 2 [2, 3] |
| Container temperature | 0.440 | 3 [2, 3] | 0.482 | 3 [2, 3] |
| Cycling-loss ratio at the reference condition | 0.379 | 4 [4, 4] | 0.342 | 4 [4, 4] |
| Discharge duration | 0.244 | 5 [5, 5] | 0.223 | 5 [5, 5] |
| Manufacturing spread | 0.152 | 6 [6, 7] | 0.135 | 7 [6, 7] |
| Rack gradient | 0.148 | 7 [6, 7] | 0.153 | 6 [6, 7] |
| Cycling depth-slope multiplier | 0.0678 | 8 [8, 8] | 0.0520 | 8 [8, 8] |
| Initial efficiency | 0.0408 | 9 [9, 10] | 0.0408 | 9 [9, 10] |
| Degradation-price ratio | 0.0406 | 10 [9, 10] | 0.0389 | 10 [9, 10] |

Table S5. Posterior expected absolute effects on mean revenue in $ thousands per module, with point ranks and central 90% rank intervals. Draws are transformed from logarithms to dollars before taking differences (Section S6). These estimates use the strict refit, and their dollar-scale effects have not been directly validated; the available direct revenue checks are on the logarithmic scale.

| Parameter | Static effect | Static rank [interval] | Evolving effect | Evolving rank [interval] |
| --- | --- | --- | --- | --- |
| Calendar-loss scale | 726 | 1 [1, 1] | 1,570 | 1 [1, 1] |
| Discharge duration | 221 | 2 [2, 2] | 515 | 2 [2, 2] |
| Container temperature | 192 | 3 [3, 3] | 459 | 3 [3, 3] |
| Cycling exponent | 145 | 4 [4, 4] | 354 | 4 [4, 4] |
| Cycling-loss ratio at the reference condition | 117 | 5 [5, 5] | 292 | 5 [5, 5] |
| Rack gradient | 75.1 | 6 [6, 6] | 189 | 6 [6, 6] |
| Manufacturing spread | 49.4 | 7 [7, 8] | 122 | 7 [7, 7] |
| Degradation-price ratio | 48.3 | 8 [7, 8] | 61.1 | 10 [9, 10] |
| Initial efficiency | 39.6 | 9 [9, 10] | 73.0 | 8 [8, 10] |
| Cycling depth-slope multiplier | 33.8 | 10 [9, 10] | 72.0 | 9 [8, 10] |

Table S6. Posterior expected absolute effects on revenue per service year in $ thousands per module-year, with point ranks and central 90% rank intervals. Draws are transformed to the reported scale before taking differences (Section S6). These strict-refit estimates have less direct validation than the primary mean-service-time effects in Table S10; logarithmic revenue checks do not establish their dollar-scale accuracy.

| Parameter | Static effect | Static rank [interval] | Evolving effect | Evolving rank [interval] |
| --- | --- | --- | --- | --- |
| Discharge duration | 15.3 | 1 [1, 2] | 32.1 | 2 [2, 2] |
| Calendar-loss scale | 14.9 | 2 [1, 2] | 34.0 | 1 [1, 1] |
| Degradation-price ratio | 5.47 | 3 [3, 3] | 1.58 | 10 [9, 10] |
| Container temperature | 2.81 | 4 [4, 4] | 9.62 | 3 [3, 3] |
| Initial efficiency | 1.38 | 5 [5, 7] | 2.55 | 7 [7, 7] |
| Cycling-loss ratio at the reference condition | 1.30 | 6 [5, 7] | 5.54 | 5 [4, 5] |
| Rack gradient | 1.21 | 7 [5, 8] | 4.00 | 6 [6, 6] |
| Cycling exponent | 1.03 | 8 [7, 8] | 5.99 | 4 [4, 5] |
| Manufacturing spread | 0.784 | 9 [9, 10] | 1.95 | 8 [8, 8] |
| Cycling depth-slope multiplier | 0.736 | 10 [9, 10] | 1.62 | 9 [9, 10] |

# S7. Predictions recorded before the runs and independent checks

Seven expectations were recorded in the plan for the simulations, PLAN.md, on 29 September 2026, before any simulation began, in the project repository rather than with an external registration service (Section S9 identifies the archive). The outcomes below use the identifiers P-GP6100-1 to P-GP6100-7 from that plan.

P-GP6100-1 was confirmed: all 1,320 fleets completed without failure. P-GP6100-2 was confirmed: the condition that activates the early-use cycling-loss term did not occur in any module on any simulated day. P-GP6100-3 was confirmed for the runs that follow SAGE's 21:00 rule (main Section 3.4): all 660 scenario pairs had identical module identities, rack positions, and manufacturing draws. In the evolving-price runs that allow discharge until midnight, identities, random seeds and rack positions stayed identical in all 660 pairs. Manufacturing draws were identical in 555 pairs and differed by less than $10^{-13}$ in the other 105, whose evolving-price fleets ran on the Lawrencium computing cluster at Lawrence Berkeley National Laboratory instead of the workstation used for the other runs. P-GP6100-4 was confirmed: it predicted that more than 10% of static training settings would have a majority of modules operating at 25 years, and 204 of 600, or 34%, did.

P-GP6100-5 failed: the static-price model for mean service time met the criteria with 600 training settings, so the additional block we had expected was unnecessary. P-GP6100-6 was confirmed: calendar-loss magnitude ranked first and temperature ranked among the leading three in both scenarios. P-GP6100-7 was also confirmed: the degradation-price ratio had a larger estimated effect on mean service time with static prices. This last comparison concerns point estimates; it is not a probability that one scenario's effect exceeds the other's. The predictions were scored on the original fits, and the two ranking predictions have the same outcome after refitting.

Seven expectations were recorded before the refit. Six were confirmed. The likelihood improved, both mean-service models met the criteria and their four leading parameters retained their ranks. The relevant signal variances were no longer at their upper bounds, static revenue-per-service-year error fell below the stated threshold, and the model for the standard deviation of service time still failed the error criterion. The expectation that at most 10 of the 114 optimizer starts would reach the iteration limit failed: 13 did. Section S5 gives the fitting evidence and changes in estimates; both fit archives remain available.

In an independent check on a second machine, we reconstructed all six responses from the 100-module records of each fleet, verified executed notebook and parameter-file hashes, checked pairing, and recomputed holdout scores from saved prediction rows. We also reconstructed the joint-draw effects and ranks of all ten response models that passed the holdout rule from their saved model objects, for the first fits and again for the refit. Parameter discrepancies caused by decimal CSV parsing were checked against the notebook's actual parser, and every mismatch was explained. For the static-price runs and the evolving-price runs that follow SAGE's 21:00 rule, separately written code reproduced every value in the tables from the design, the fleet records, the saved refit models and their archived effect records. For the evolving-price runs that allow discharge until midnight, it reproduced the evolving-price values from the fleet records and the stored fitted hyperparameters. It matched 300 of 356 printed values exactly, and the other 56, which depend on random draws from the fitted models, within their sampling error.

# S8. Comparing discharge durations with other parameters kept fixed

We evaluate two-, three- and four-hour discharge at the same 8,192 combinations of the other parameters, so every other parameter has the same value for all three durations, which is not true of groups of training settings. Revenue estimates use the lognormal posterior mean, the average prediction on the dollar scale implied by the normal distribution fitted to log revenue, which accounts for uncertainty when converting back from logarithms; simply exponentiating the mean log revenue would give a different result. These comparisons remain emulator estimates over the chosen parameter distribution.

Table S7. Predicted outcomes for different discharge durations on fixed hardware. All durations use the same 8,192 settings of the remaining parameters and the mean predictions from models that met the holdout criteria. Revenue uses the lognormal mean; revenue per service year is in $ thousands per year. These are emulator comparisons conditional on the assumed price schedules, not new simulator runs or forecasts of actual service life and revenue. Values use the strict refit.

| Scenario | Response | 2 h | 3 h | 4 h | 4 h minus 2 h |
| --- | --- | --- | --- | --- | --- |
| Static | Mean service time (years) | 17.6 | 16.8 | 15.9 | −1.74 |
| Static | Mean revenue ($ thousands) | 376 | 523 | 595 | 219 |
| Static | Revenue per service year ($ thousands/year) | 20.1 | 29.4 | 35.4 | 15.3 |
| Evolving | Mean service time (years) | 17.9 | 17.3 | 16.7 | −1.23 |
| Evolving | Mean revenue ($ thousands) | 753 | 1,050 | 1,260 | 509 |
| Evolving | Revenue per service year ($ thousands/year) | 37.9 | 55.4 | 70.0 | 32.1 |

## S9. Reproducibility and computing cost

The data archive (DOI 10.5281/zenodo.25434977) keeps the executed notebook and its parameter file, the designs and seeds, each fleet's parameter and initialization records, module tables and outcome summaries, the fitted models, and the scores and check records; the analysis code is archived separately (DOI 10.5281/zenodo.25434852; https://github.com/Steve-Harris-LBL/SAGE-sensitivity). It does not keep the hourly records of the simulations. The original fits are kept separately from the stricter fits used in the paper. A file manifest records the relative path, size and SHA-256 hash of every file.

The SHA-256 hash of the executed notebook begins 433ee151d1ef1c3e and that of the calibrated reference parameter file begins 3dab9e4ea34f92ca, and each run stores the parameter values changed for it. Within the archives, paths keep the project structure. For static prices, gp_6100_total_loss_20260929 contains the simulations, fits/first_block_refit_tight_20261003_171442 the reported fits, and fits/first_block_20261003_094347 the original fits. For evolving prices, gp_6100_open_evening_20261215 contains the simulations, and its folder analysis/fit_open_evening/fits holds the reported fits in first_block_refit_tight_20261216_182959 and the original fits in first_block_registered_rule_20261216_203711. The code repository's README lists the dependencies of the simulator and the scoring, the exact versions of the installed packages, and the script for each analysis. Its verify_release.py checks every archived file against the manifest.

We obtained the price summaries by rerunning the executed generator of weather and prices for each archived holdout seed and for the separate reference seed, and the reported scenario means use only the 60 holdout seeds in each price scenario. The archived coordinate check confirms that the generated weather and prices are identical with and without the selected overrides used in the simulations at its checked points. The package keeps the generator script, the per-seed summaries and their hashes. These statistics describe generated histories over the full 25-year period; they are not forecasts of market prices. They are not weighted by module survival, dispatch or the training fleet's revenue.

The recorded elapsed times of the 1,320 training and holdout fleets sum to 569 worker-hours. On one workstation, the 660 static-price and 555 evolving-price fleets took 545 hours, an average of 26.9 minutes per fleet. The other 105 evolving-price fleets ran on the Lawrencium cluster (Section S7) and took 24.1 hours, an average of 13.8 minutes per fleet. This sum is not CPU time or the duration of the simulations from start to finish, because jobs ran concurrently and hibernation affects elapsed time. Fitting and effect calculation on the same workstation took approximately 127 minutes for the refit and 21.1 minutes for the original fits. These timings do not by themselves show what could be saved by omitting a parameter or an aging process; Section S15 reports separate tests of simplification. The 425 evolving-price fleets in the additional tests (Sections S13 to S15) also ran on the cluster. The static-price fleets in those tests ran on the workstation, except the 58 in the calendar-aging test (Section S13), which ran on a second workstation. The 26 fleets run on both the workstation and the cluster met our rule for agreement between machines. The rule requires the same modules in the same order with identical identifiers, random seeds and retirement status, every service life within one simulated day, every module's revenue within 0.1% and every fleet response within 0.01%. In all 26, service lives were identical and revenues differed by less than $10^{-14}$ in relative terms.

The adopted continuation rule left accumulated loss unchanged at 1,428,282 module calendar steps, 0.0073% of the 19.7 billion calendar steps, in 179 of the 1,320 fleets. We record this behavior rather than modify the runs after seeing it. That the break-in term never activated applies only to this hardware and the operating ranges tested.

## S10. Effects calculated from the mean prediction alone

Table S8 gives parameter effects calculated from the emulator's mean prediction alone for the five outcomes that met the holdout criteria. One of them is the fraction still operating, which we include only for comparison because some of its predictions fall outside zero to one. We use differences with a normalized step of 0.01 at 8,192 scrambled-Sobol settings, compare four hours with two for duration, and use the lognormal mean for revenue. Unlike the main effect statistic, this calculation does not add the contribution from uncertainty in the local slopes.

Table S8. Mean absolute effect of the posterior mean over 8,192 settings, static / evolving. Units are years for the two service-time responses, fraction for modules operating at 25 years, $ thousands per module for mean revenue, and $ thousands per module-year for revenue per service year. Rows follow the order of Table S11. Values are from the strict refit.

| Parameter | Mean service time | Fifth-percentile service time | Fraction operating at 25 years | Mean revenue | Revenue per service year |
| --- | --- | --- | --- | --- | --- |
| Calendar-loss scale | 19.0 / 19.3 | 20.4 / 20.7 | 0.994 / 1.01 | 677 / 1,430 | 13.1 / 31.8 |
| Container temperature | 5.07 / 5.22 | 5.15 / 5.40 | 0.263 / 0.287 | 172 / 399 | 2.40 / 8.61 |
| Cycling exponent | 2.86 / 2.98 | 2.82 / 3.02 | 0.279 / 0.297 | 113 / 279 | 0.717 / 4.63 |
| Cycling-loss ratio at the reference condition | 2.58 / 2.63 | 2.66 / 2.70 | 0.211 / 0.209 | 98.6 / 243 | 0.875 / 4.61 |
| Discharge duration | 2.28 / 2.00 | 2.68 / 2.36 | 0.209 / 0.186 | 220 / 515 | 15.3 / 32.1 |
| Rack gradient | 1.95 / 2.02 | 2.83 / 2.96 | 0.0858 / 0.0949 | 67.8 / 163 | 0.959 / 3.64 |
| Manufacturing spread | 0.787 / 0.747 | 4.17 / 4.00 | 0.0774 / 0.0735 | 30.3 / 79.7 | 0.354 / 1.30 |
| Degradation-price ratio | 0.846 / 0.287 | 0.816 / 0.341 | 0.00998 / 0.00727 | 37.3 / 29.4 | 4.86 / 0.840 |
| Cycling depth-slope multiplier | 0.416 / 0.434 | 0.304 / 0.353 | 0.0269 / 0.0213 | 18.7 / 44.2 | 0.253 / 0.816 |
| Initial efficiency | 0.340 / 0.288 | 0.252 / 0.234 | 0.00853 / 0.0111 | 27.5 / 46.0 | 1.29 / 2.21 |

For mean service time, the two summaries give the same parameter order with evolving prices, while with static prices manufacturing spread and the degradation-price ratio have ranks 7 and 8 in one summary and 8 and 7 in the other. The main effect is 1.05 times the mean-prediction effect for calendar-loss scale but 1.8 to 2.0 times it for the initial efficiency. For the operating fraction the ratios range from 1.2 to 5.3, and with static prices two pairs of parameters are also in opposite order in the two summaries. For revenue per service year, the six smallest main effects are 1.1 to 2.9 times their mean-prediction values. These comparisons show why the order of parameters with smaller estimated effects is less certain: the main statistic includes uncertainty about the emulator's slopes as well as the estimated response of the simulator.

## S11. Mathematical definitions and model equations

The equations below define the service, revenue and sensitivity measures used in the text, while the model coefficients and operational limits remain in the executed notebook and parameter archive (Section S9). A posterior quantity describes the fitted Gaussian process after conditioning on the training data, and its latent response is the fitted relationship before observation noise is added. A finite difference estimates a slope from two nearby predictions, and an absolute effect measures the size of that change without its sign.

For module $j$, $t_j$ is the smaller of retirement time $T_j$ and $\tau = 25$ years. With $N = 100$ modules, mean service time and the fraction still operating are

$$\mu^{\tau} = \frac{1}{N}\sum_{j=1}^{N} t_j, \quad p_{\tau} = \frac{1}{N}\sum_{j=1}^{N} 1\{\text{module } j \text{ operating at } \tau\} \quad \text{(S1)}$$

The indicator uses the stored operating status, rather than assuming that every time equal to $\tau$ denotes survival. Revenue per service year is the mean of module ratios, not a ratio of fleet means:

$$r_{\text{service}} = \frac{1}{N}\sum_{j=1}^{N} \frac{R_j}{t_j} \quad \text{(S2)}$$

Let $m(x)$ and $v(x)$ be the latent GP posterior mean and variance on the modeled scale. Let $\sigma_n$ squared be the fitted constant noise variance, and $V_{\text{samp}}(x)$ the estimated module-sampling variance for mean service time, the fifth percentile and the standard deviation (zero for the other fitted responses). The scored predictive interval is

$$m(x) \pm 1.959964\,(v(x) + {\sigma_n}^2 + V_{\text{samp}}(x))^{1/2} \quad \text{(S3)}$$

For revenue we fit log revenue, then exponentiate the interval endpoints to convert them to the original revenue scale. Fitted hyperparameters and sampling-variance estimates are kept fixed. These intervals do not separately identify variation between weather and price realizations. They describe emulator uncertainty about simulator outputs under the specified scenarios, not uncertainty in future market prices or actual project income.

Let $u$ be a mapped parameter in the unit cube. For continuous coordinate $k$, $u+$ and $u-$ differ only in that coordinate by a step of 0.01 below and above, shortened where necessary to stay within the allowed parameter range. Define the finite-difference operator

$$\Delta_k f(u) = \frac{f(u^+) - f(u^-)}{{u^+}_k - {u^-}_k} \quad \text{(S4)}$$

For duration, $\Delta_k f$ is instead the difference between four- and two-hour predictions at the same other coordinates, without dividing by two hours. In the effect definitions, $f$ and $m$ denote the function and its posterior mean on the original response scale; for revenue, $m$ is the lognormal mean rather than the mean log revenue. For $J$ integration settings, the two effect summaries are

$$A_k = \frac{1}{J}\sum_{i=1}^{J} E[|\Delta_k f(u_i)| \mid \text{data}], \quad B_k = \frac{1}{J}\sum_{i=1}^{J} |\Delta_k m(u_i)| \quad \text{(S5)}$$

Statistic A uses 200 joint draws at 128 shared settings, and B uses the mean prediction at 8,192 settings. If both exact expectations used identical settings and the same linear differencing operation, Jensen's inequality would give $A \geq B$, and the difference would describe the contribution from uncertainty in local slopes, not error relative to the simulator. The tabulated values use different settings, however, and A is estimated from draws, so subtracting them does not give that exact decomposition. For revenue, differences are taken after exponentiating draws, and B uses the lognormal mean on the original scale. These statistics measure absolute local changes; they are not shares of output variance, Sobol indices, or changes between the endpoints of the full range for continuous parameters.

A mathematical check is available if the response changes in only one direction as a parameter increases, which is termed monotonicity, and is absolutely continuous, so that it can be recovered by integrating its derivative. Uniform integration of the absolute slope then gives the absolute difference between the endpoints, which cannot exceed the response's range, and averaging over the other parameters preserves the bound. We have not established monotonicity everywhere in the simulator, so this bound alone cannot measure how much an emulator overestimates an effect. Numerical approximations also need care. Central differences preserve the endpoint change for a monotone response with uniform integration when all response changes lie at least two steps away from each boundary, clipping at the boundary changes the weights, and a finite set of evaluation settings adds an integration approximation. Section S14 reports tests of selected step-by-step increases in calendar loss and of all-survivor pairs, although survival at a central setting alone does not establish that neighboring settings give zero difference.

A slope whose predicted mean is zero still has a positive expected absolute value if it is uncertain. For a Gaussian slope with standard deviation $\sigma k$, that value is $\sigma k$ times the square root of $2/\pi$. It provides a reference for an effect caused entirely by slope uncertainty. It is not a threshold with a specified error rate for deciding whether a simulator effect is nonzero, and subtracting it does not yield an estimate guaranteed to equal the simulator's effect on average over repeated sampling (an unbiased estimate).

$$Z_k \sim N(0, {\sigma_k}^2) \Rightarrow E|Z_k| = \sigma_k \, (2/\pi)^{1/2} \quad \text{(S6)}$$

Within each sampled response relationship b, we average each parameter's absolute effect across settings and rank the averages from largest to smallest. Exact ties receive their average rank. The reported interval is bounded by the fifth and 95th percentiles of that parameter's rank in all draws:

$$I_k = [Q_{0.05}({\text{rank}_k}^b), Q_{0.95}({\text{rank}_k}^b)] \quad \text{(S7)}$$

For the calendar law at constant temperature T and state of charge z, let $q_1(T,z)$, $q_2$ and $q_3(T,z)$ denote the limiting fractional loss, inverse time scale and time exponent, respectively. With module quality $\varphi$ and calendar-loss scale $s_{\text{cal}}$, the loss curve is

$$q_{\text{cal}}(t) = \frac{s_{\text{cal}}}{\varphi} \, q_1(T,z) \tanh\left[\frac{(q_2 t)^{q_3(T,z)}}{2}\right] \quad \text{(S8)}$$

Time is in days. When temperature or state of charge changes, the code finds the time on the new loss curve, called the virtual time, that corresponds to the loss already accumulated, and then advances that time by the next hourly exposure. If the accumulated loss already reaches or exceeds the limiting loss of the new curve, it is kept unchanged. This is the adopted continuation rule, not a field-validated description of changing conditions. Section S3 gives the cycling law and the transformation at the reference point; the law's break-in term remains in the code even though it did not activate in these simulations.

The equations below describe the temperature adjustment and the objective used to choose a charging schedule:

$$T_{\text{cell}} = T_{\text{container}} + g \, \rho + K_T \max(0, P_{\text{heat}}) \quad \text{(S9)}$$

$$c^* = \arg\min_{c \,\in\, \text{feasible candidates}} \{C_{\text{charge}}(c) + \lambda[\Delta q_{\text{cal}}(c) + \Delta q_{\text{cyc}}(c)]\} \quad \text{(S10)}$$

Tcontainer is the hourly container air temperature, the chosen setpoint plus 0.0833 times the difference between outdoor temperature and its mean. The rack gradient g describes the temperature difference along the rack, $\rho$ locates a module between zero and one along it, and KT converts generated heat Pheat to a temperature rise. Heat generation is Pgrid(1/ηdis − 1) during discharge, Pgrid(1 − ηch) during charge, and zero while idle, where Pgrid is grid power and ηdis and ηch are the discharge and charge efficiencies. In the objective, c denotes a candidate charging schedule, $c^*$ the selected schedule, Ccharge its electricity cost, and Δqcal and Δqcyc its predicted increments of calendar and cycling loss, all calculated using the same forecast supplied to the charging algorithm within the simulation. This operational forecast is part of the simulated dispatch procedure; it does not make the assumed long-term price schedule a market forecast. Discharge is placed first, in the block of consecutive hours with the highest total forecast price among the blocks that leave enough hours beforehand for charging. SAGE requires the block to end by 21:00, and the static-price runs follow that rule. In the evolving-price runs the block could end at any hour up to midnight, which is a deviation from SAGE (main Section 2.1). The charging algorithm compares feasible schedules using electricity cost plus $\lambda$ times the predicted calendar and cycling loss, where the degradation price $\lambda$ equals the calibrated price multiplied by the varied ratio. A persistent reference module is used to calculate the common schedule, and individual fleet modules retain their own physical operating limits.

## S12. Simulated service time and survival to 25 years

Figure S2 shows service time against each leading parameter and uses color to show how many modules remain operating at the end of the simulation. Other parameters vary at the same time, so these plots describe the simulated data and do not show the effect of one parameter with the others kept fixed.

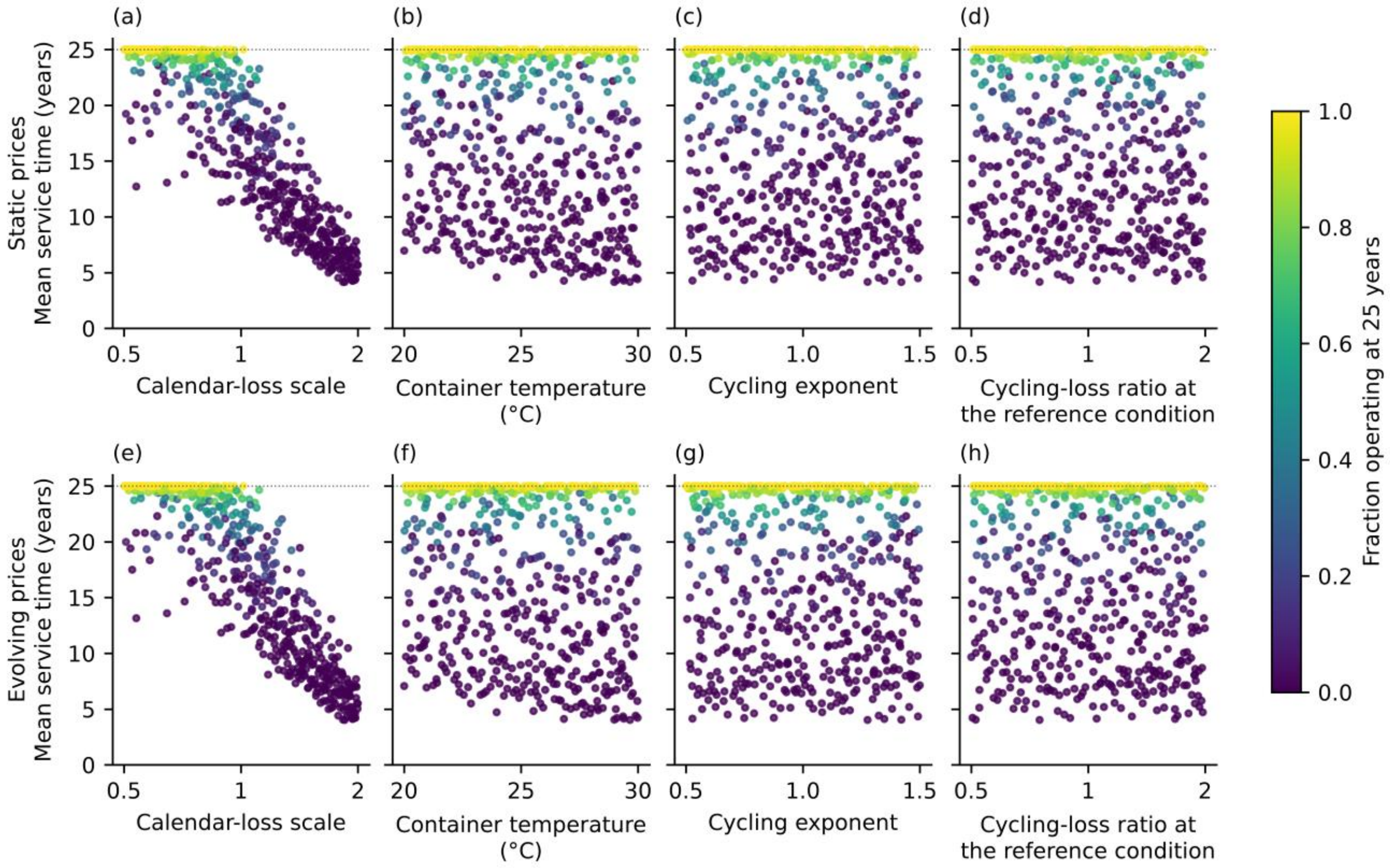

Figure S2. Simulated mean service within 25 years against each leading parameter: (a) to (d) static prices; (e) to (h) evolving prices. Color shows the fraction of modules still operating at 25 years. Each scenario contains 600 training settings. Because the other parameters also vary, these plots show the observed range and the effect of the time limit but do not show the sensitivity to any single parameter or identify every combination at which modules survive to 25 years.

# S13. Testing the shape of the calendar-aging curve

The main analysis varies the overall size of calendar loss while keeping the rest of the adopted calendar law fixed. We therefore ran a separate set of paired simulations to measure how changes to the shape of the curve affect average service time and the other fleet outcomes. These runs are direct comparisons at specific settings; they do not add training data to the emulator or produce a new global ranking.

At constant temperature and state of charge, calendar loss after $t$ days is $q1 \tanh((q2\, t)^{q3} / 2)$, where the amplitude $q1$ sets the limiting loss, $q2$ sets the time scale and $q3$ determines how loss changes with time. Temperature and state of charge affect $q1$ and $q3$ according to the adopted equations, including the anode-potential relationship.

We defined four multipliers that vary the curve while keeping its form, each equal to one for the published law. The time-scale multiplier changes $q2$. The exponent multiplier changes $q3$ and adjusts $q2$ so that the loss after one year at constant conditions is unchanged when the other multipliers equal one. The temperature and state-of-charge slope multipliers change how strongly log $q1$ responds to those quantities at 25 °C and 50% state of charge, while preserving $q1$ at that reference point. We set each multiplier to 0.8 and to 1.25; these factors were selected before the runs and are test scenarios, not uncertainty bounds for the published coefficients.

The test used four settings of the ten parameters, the reference setting and three others chosen before any run from the parameter values alone: cool with short discharge and low loss scales, warm with long discharge and high loss scales, and mixed (Table S9). The mixed setting combines a container cooler than the reference, an intermediate discharge duration, a larger temperature difference along the rack, and aging coefficients above and below their reference values; these names label parameter combinations, not observed outcomes. At each setting and in each price scenario we ran the published law, each multiplier alone at 0.8 and at 1.25, and four combinations of all four multipliers. The combinations were all at 0.8, all at 1.25, time scale and exponent at 1.25 with both slopes at 0.8, and the reverse. That makes 13 fleets per setting and price scenario and 104 fleets in all, each with 100 modules and running for 25 years, as in the main simulations. All fleets at one setting share the same weather and price draws and the same modules, so each comparison is between paired modules, and the changed law is used both when the schedule is planned and when the modules age.

Table S9. Parameter values at the four settings used to test the calendar-aging curve (Section S13) and the fleet of identical modules (Section S15). The cycling rate-coefficient multiplier was 1 at every setting.

| Parameter | Reference | Cool | Warm | Mixed |
| --- | --- | --- | --- | --- |
| Container temperature (°C) | 25 | 20 | 30 | 22.5 |
| Discharge duration (h) | 4 | 2 | 4 | 3 |
| Rack gradient (°C) | 5 | 1 | 9 | 9 |
| Calendar-loss scale | 1 | 0.5 | 2 | 1.5 |
| Cycling-loss ratio at the reference condition | 1 | 0.5 | 2 | 0.75 |
| Cycling exponent | 1.128 | 1.128 | 1.128 | 1.5 |
| Cycling depth-slope multiplier | 1 | 1 | 1 | 1.25 |
| Manufacturing spread | 0.02 | 0.02 | 0.02 | 0.2 |
| Degradation-price ratio | 1 | 2 | 0.5 | 0.5 |
| Initial efficiency of charging and discharging | 0.95 | 0.97 | 0.945 | 0.96 |

To compare each shape change with a change in the overall magnitude of calendar loss, we also multiplied the original calendar-loss scale by 0.8 or 1.25 at the same settings, wherever the result stayed inside the range in main Table 1, which added 12 fleets. We then compare the absolute change in mean service caused by a shape change with that caused by multiplying calendar-loss scale by the same factor, at the same setting and price scenario.

Before running any fleet, we fixed the settings, factors, seeds, scoring code, tolerances and possible outcome statements. We call a change material when the magnitude of its point estimate, the single estimated change as distinct from its uncertainty interval, exceeds the specified tolerance. The tolerances are 0.10 year for mean service time, 0.20 year for the fifth percentile of service time, 0.10 year for the standard deviation of service time, 0.01 for the fraction still operating, 1% for each revenue measure, and 0.005 for final state of health. A change is classified as within tolerance only when both the estimate and its bootstrap interval lie inside those limits, and a valid comparison is left unclassified when its point estimate lies within the tolerance but its bootstrap interval extends outside it. The intervals use 10,000 resamples of paired modules, with the same resamples shared among comparisons at a setting. They describe the uncertainty in the measured changes from resampling modules, conditional on the fixed weather and price draws, and are not intervals predicted by an emulator.

Before the test we checked the modified code on fleets of five modules. With every multiplier equal to 1, the modified code reproduced the unmodified simulator exactly in both price scenarios, and the two machines that ran the checks produced identical output. A run with all four multipliers at 1.25 was also identical on the two machines, and in it every call of the calendar law, during planning and during module aging, received the changed coefficients. On a grid from 0 to 60 °C and from 0 to 100% state of charge, every variant gave a positive amplitude and exponent and a loss that did not decrease from one day to the next.

The four settings do not sample the full ten-parameter domain, so a change below the stated tolerance here cannot show that changing the calendar shape has equally small effects at other parameter settings. The factors 0.8 and 1.25 also do not represent the range of differences between the source cells and another product. The test leaves unchanged the exponent's dependence on temperature and state of charge, the anode-potential curve, and the continuation rule applied to accumulated loss when temperature or state of charge changes. Its results are differences between selected simulator runs, while Table S11 gives emulator slopes averaged across the parameter domain, so we compare the shape changes with the matched calendar-scale changes above rather than treating them as entries in the global ranking.

All 116 fleets completed, and every check confirmed that the changed law was used in both schedule planning and module aging. Changing the shape of the calendar law produced a material change in mean service time at three of the four tested settings. At the three settings other than the cool, low-loss setting, 70 of the 72 comparisons of a shape variant with the published law changed mean service time by more than 0.10 years, and every such change had its whole bootstrap interval beyond the tolerance. At the cool setting every module of every fleet was still operating at 25 years, so capped service time did not change, although mean final state of health differed from the source shape by up to 0.033. Capped service time therefore did not show those differences in degradation at that setting. The test included 128 shape comparisons, counting each low factor against its high factor as well as each variant against the published law. The change exceeded the tolerance in 94 of them for mean service time, 79 for the fifth percentile and 57 for the within-fleet standard deviation. It did so in 13 for the fraction still operating, 99 for mean revenue, 88 for revenue per service year and 22 for mean final state of health.

Of the four shape parameters tested, changing the time exponent produced the largest change in service time. At the reference setting, factors of 0.8 and 1.25 changed mean service time by 4.0 to 5.1 years while preserving the loss after one year, which is 1.01 to 1.11 times the change produced by the same factor applied to calendar-loss scale. The same ratio was 0.89 to 0.96 at the mixed setting and 0.51 to 0.68 at the warm setting. In the ten valid comparisons of a low or high factor at a setting and price scenario, changing the time scale produced 0.37 to 0.54 of the calendar-scale change. Changing the dependence of the amplitude on temperature and on state of charge produced 0.08 to 0.45 and 0.03 to 0.20, respectively. At the reference setting, the state-of-charge change had effects of opposite sign in the two price scenarios. Some modules reached 25 years with the low factor at the reference and mixed settings, which slightly reduced these differences in capped time.

These tests show that changing calendar-curve shape can change average service time by more than the stated tolerance at the tested settings; they do not replace the parameter ranking averaged across the full study ranges. The design, fixed scorer, run records and results are archived in _ops/calendar_shape_20261003/v2.

## S14. Direct simulator checks

We used 710 additional fleets to test selected emulator effects directly against SAGE. We fixed their settings, scoring rules and possible outcome statements before these runs but after inspecting the original simulations, so they are follow-up checks of the original analysis.

For each of the ten parameters in each price scenario, we ran matched pairs of fleets that differed only in that parameter and compared the measured change in mean service time with the emulator's estimate for exactly the same pair. For continuous parameters the change is divided by the parameter separation in normalized units, and for duration we compare four-hour with two-hour discharge. We average the magnitudes of the slopes, or of the duration differences, across the selected locations, where a location is one combination of the other parameter values, not a geographic site. Table S10 reports the measured value and the emulator's mean and 90% interval for this same statistic.

The number of repeated histories depends on the parameter. Calendar-loss scale and the degradation-price ratio use three histories at each of six locations, while the cycling depth-slope multiplier, the initial efficiency and manufacturing spread use three locations with repeated histories, and manufacturing spread also includes separate fleet replicates. The other five parameters use one history at each location. For the replicates with a fixed fleet and different histories, the slopes are averaged with their signs before absolute values are taken. For manufacturing spread, the scorer adds the mean signed slope over histories to the mean signed slope over independent fleets and then subtracts the slope from the fleet and history shared by both groups. It takes the absolute value of this combined estimate at each location before averaging across locations. For the standardized difference between the simulator and emulator slopes, the two estimated variances of the means are added. Table S10 records each design, and the uncertainty intervals predicted by the emulators apply individually to these effect comparisons, not jointly to all of them.

Table S10. Effects measured by additional SAGE runs compared with emulator estimates at identical parameter pairs. Each effect summarizes how much changing one parameter changes mean service within 25 years, with the other parameters kept fixed within each pair of runs. Continuous-parameter effects are mean absolute slopes in years per full normalized range; duration is the absolute four-hour minus two-hour difference in years. The emulator column gives the predicted mean effect and central 90% uncertainty interval for that effect. Consistent means the simulator effect lies inside that interval; Emulator high means it lies below the interval's lower end, so the predicted effect is too large.

| Parameter | Scenario | Simulator design | Simulator | Emulator mean [90% interval] | Reading |
| --- | --- | --- | --- | --- | --- |
| Container temperature | Static | 1 history, 6 locations | 4.28 | 4.52 [3.50, 5.56] | Consistent |
| Discharge duration | Static | 1 history, 6 locations | 1.34 | 1.51 [1.20, 1.85] | Consistent |
| Rack gradient | Static | 1 history, 6 locations | 1.72 | 1.83 [1.33, 2.35] | Consistent |
| Calendar-loss scale | Static | 3 histories, 6 locations | 15.8 | 16.8 [14.0, 19.4] | Consistent |
| Cycling-loss ratio at the reference condition | Static | 1 history, 6 locations | 2.75 | 2.50 [1.80, 3.29] | Consistent |
| Cycling exponent | Static | 1 history, 6 locations | 3.14 | 4.04 [3.23, 4.97] | Emulator high |
| Cycling depth-slope multiplier | Static | 3 histories, 3 locations | 0.168 | 0.563 [0.196, 0.978] | Emulator high |
| Manufacturing spread | Static | 3 histories and 3 fleets, 3 locations | 0.405 | 0.731 [0.277, 1.27] | Consistent |
| Degradation-price ratio | Static | 3 histories, 6 locations | 0.643 | 0.741 [0.454, 1.06] | Consistent |
| Initial efficiency | Static | 3 histories, 3 locations | 0.130 | 0.613 [0.224, 1.08] | Emulator high |
| Container temperature | Evolving | 1 history, 6 locations | 4.56 | 4.54 [3.46, 5.64] | Consistent |
| Discharge duration | Evolving | 1 history, 6 locations | 1.19 | 1.31 [0.993, 1.64] | Consistent |
| Rack gradient | Evolving | 1 history, 6 locations | 1.84 | 1.89 [1.36, 2.45] | Consistent |
| Calendar-loss scale | Evolving | 3 histories, 6 locations | 16.3 | 17.3 [14.5, 20.1] | Consistent |

| Parameter | Scenario | Simulator design | Simulator | Emulator mean [90% interval] | Reading |
| --- | --- | --- | --- | --- | --- |
| Cycling-loss ratio at the reference condition | Evolving | 1 history, 6 locations | 3.00 | 2.58 [1.83, 3.46] | Consistent |
| Cycling exponent | Evolving | 1 history, 6 locations | 3.59 | 4.30 [3.42, 5.31] | Consistent |
| Cycling depth-slope multiplier | Evolving | 3 histories, 3 locations | 0.162 | 0.553 [0.193, 0.963] | Emulator high |
| Manufacturing spread | Evolving | 3 histories and 3 fleets, 3 locations | 0.551 | 0.790 [0.311, 1.37] | Consistent |
| Degradation-price ratio | Evolving | 3 histories, 6 locations | 0.198 | 0.487 [0.254, 0.760] | Emulator high |
| Initial efficiency | Evolving | 3 histories, 3 locations | 0.110 | 0.558 [0.201, 0.984] | Emulator high |

Fourteen of the 20 effects on mean service measured in the additional simulations lay within the corresponding uncertainty intervals predicted by the emulators, and Table S10 gives all the individual values and intervals. The other six measured effects were below the lower ends of their intervals, so the emulator predicted larger changes in service time than the simulator produced at those settings. They were the cycling exponent, the cycling depth-slope multiplier and the initial efficiency with static prices, and the cycling depth-slope multiplier, the degradation-price ratio and the initial efficiency with evolving prices. All 20 comparisons could be scored, and the specified rule for an effect larger than the emulator predicted was not met in any of them. These selected, related comparisons do not estimate a universal coverage rate.

The same pairs of runs also give the changes in the other outcomes, which we compared with the emulators' 90% intervals in the same way. For the fifth percentile of service time, 13 of the 20 measured effects lay inside the interval, including the effect of manufacturing spread in both scenarios, and the other seven lay below it. For log mean revenue, 16 lay inside and four below. For log revenue per service year, 14 lay inside and four below. The other two, for discharge duration and rack gradient with evolving prices, lay slightly above the interval. Each of those two parameters was tested in one history, and our rules do not count a result above the interval in one history as evidence that the emulator's estimate is too small. For the fraction still operating, four lay inside and 16 below, which is a further reason not to use the rankings in Table S4. The revenue comparisons use logarithms, so they do not directly validate the effects in Tables S5 and S6.

Increasing calendar-loss scale did not increase mean service time or the fraction still operating in any of the 64 tested steps. At the same points the emulator's mean prediction increased at seven steps for service time and at 19 for the operating fraction, and SAGE did not reproduce these local reversals. Simulator values fell inside the emulator's 95% predictive intervals at 67 of 72 tested points for service time and 64 of 72 for the operating fraction. Because these points are related steps of one sequence, the counts describe this check rather than a new independent holdout test, and the observed direction does not establish the behavior between points or throughout the parameter domain.

Five of the six study expectations recorded before these checks were confirmed. The stored static-price fleet reproduced exactly. The stored evolving-price fleet, rerun on the Lawrencium cluster, did not: 62 of its 100 modules differed in the last digits of their records, so P-VAL-1 failed as written. Every service life was identical, and revenue differed by about $10^{-15}$ in relative terms (Section S9). At all 24 pairs selected where every module was expected to remain operating at 25 years, both fleets remained fully operating at 25 years. Setting the varied parameter 0.05 below and above its central value on the zero-to-one scale therefore did not change mean service time or the operating fraction (P-VAL-2). The two outcomes did not increase in any of the 64 calendar-loss steps (P-VAL-3). At the six test locations with one history each, the four expected leading parameters also had the four largest measured absolute effects in both scenarios (P-VAL-4). All eight summaries for the four parameters with the smallest original estimated effects were below their estimates from the original fits (P-VAL-5). The standard deviation of mean service time over five histories was below 0.5 years at each of the 12 combinations of location and scenario (P-VAL-6). Each result applies to its specified design.

We also compared the fitted constant noise variance with the variation in mean service time among repeated histories. The fitted noise variance fell below the prescribed lower comparison limit in all four groups with nonzero, interpretable variance estimates, and the two other groups had zero observed variance and were not assigned a reading. The observed variances were at most about 0.0001 square year, corresponding to standard deviations of at most about 0.01 years, so the fitted constant did not represent this measured variation between histories.

We also checked whether the estimated slopes changed when the parameter step was smaller. For mean service time, steps of 0.01 and 0.02 below and above the central scaled parameter value satisfied the specified tolerance relative to 0.05 in all eight comparisons, but for the operating fraction only five of eight did. The other three involved calendar-loss scale near transitions between survival and retirement, at two locations with static prices and one with evolving prices, where the operating fraction changes in increments of 0.01 because each fleet contains 100 modules.

## S15. Additional tests of simplification

We tested whether changing the selection and number of training simulations altered predictive performance, and how replacing a varied fleet with one identical module changed average service, early retirement and variation among modules. The protocols fixed seeds, scoring rules and expectations before the additional jobs, and we kept the original archives and did not change the original rule for adding simulation blocks. The evidence from continuing the optimizer is collected in Section S5.

To test training choices, we fitted mean service time and log mean revenue with 10, 8, 6, 4 and 2 parameters in both scenarios. The parameters were ordered by effects calculated from fits to the training data, and the holdouts were not used to select that order. The first study took the first 100, 200, 300, 400, 500 and 600 runs in the order of the original Sobol sampling sequence. We then shuffled the 600 training runs in three specified ways and repeated the fits using the first 100 to 500 runs in each ordering, which added 300 fits. Smaller subsets were contained within larger ones, and we reused the existing fits to the whole block at 600 runs. The shuffles used NumPy default_rng with seeds 20261007, 20261008 and 20261009, starting from rows sorted by Sobol index and using the same permutations in both scenarios. This tests subsets of one existing design, not independent new sets of simulations. Because the holdouts had already been inspected, the exercise tests whether the conclusions change when training runs are selected differently, not how the models perform on holdouts not previously examined.

With ten parameters, the mean-service-time models met both prediction criteria at 100 training runs in every ordering. For log revenue, the smallest passing sample sizes among the tested sizes were 100, 200 and 100 in the three shuffles with static prices, and 100, 400 and 100 with evolving prices; these differences came from interval coverage rather than from prediction error alone. Four-parameter models failed for both outcomes in both scenarios at every tested sample size, and at 500 runs the error increased as parameters were reduced from six to four to two in every shuffle, scenario and outcome. A reduced emulator treats the effects of the omitted parameters as scatter, and that scatter sets a lower limit on its normalized error that more training runs cannot reduce. These failures therefore show that the six omitted parameters cause enough variation to prevent a four-parameter emulator from meeting the criteria. They do not show how many training runs a reduced emulator would need. One of the retained additional fits reached the iteration limit, and its record and model remain available. All four expectations for this test were confirmed, but we cannot infer that another selection of training settings would give the same results, or that fewer than 100 runs would meet the criteria.

To test replacing the fleet, we compared three simulations at each setting: 100 varied modules, 100 identical modules, and one of those identical modules. We made the modules identical by setting manufacturing spread and the rack-temperature gradient to zero. The latter removes a positive temperature offset as well as temperature differences among modules. This comparison therefore combines uniform aging properties with removal of rack-related warming, without separating their contributions. Each module still represented a 1,000 kW, 6,100 kWh system, and the aging laws, dispatch method and matched seeds stayed fixed. We tested the reference setting first and then the cool, warm and mixed settings (Table S9), in both scenarios. All 18 additional fleets completed, the six varied-fleet tables reproduced the earlier calendar-shape controls exactly, and each identical module gave the same trajectory as the single-module run.

With static and evolving prices, the combined removal of aging-property differences and rack-related warming increased mean service time by 0.77 and 0.90 years at the warm setting, 1.86 and 2.16 years at the reference setting, and 1.98 and 2.40 years at the mixed setting. At the cool setting every module survived 25 years, so the mean and fifth percentile of service time stayed at 25 years even though final state of health changed. A fleet of identical modules does not have any variation in retirement times, so it cannot preserve the original early-retirement distribution. Four of the five expectations for this test were confirmed, but the expected range of savings in computing time was not.

The static-price timings were measured on one workstation while other checks used the same processors, and although the three runs in each comparison were sequential, the background load changed. The evolving-price timings were measured on one node of the Lawrencium cluster. The ratio of computing time for the varied 100-module fleet to that for a single identical module was 8.38 at the cool static setting and 4.76 and 4.02 at the reference setting. It was 2.41 and 1.73 at the warm setting, and 4.55 and 2.77 at the mixed setting. The cool evolving ratio was 5.26. All ratios describe these machines at the observed loads, not measurements made at identical processor loads or a saving guaranteed on other machines.

## S16. Complete numerical results and additional diagnostics

The main text emphasizes the leading influences and illustrative applications. This section retains the full numerical rankings, prediction checks and scenario comparisons. These remain conditional on the model, parameter ranges, price scenarios and dispatch rules; they are not transferable rankings or forecasts. Tables S11 to S13 give the full numerical results; Figures S3 to S5 show all parameters, calendar-curve comparisons and paired price-scenario outcomes.

Table S11. Estimated effect of each parameter on average service within 25 years, in years. For a continuous parameter, the effect is the average size of the local slope, per full rescaled parameter range. For discharge duration, it is the average size of the difference between four-hour and two-hour discharge. Each value is the posterior expected absolute effect, which includes the uncertainty about these changes (main Section 2.3). Ranks come from 200 sampled relationships between the parameters and the outcome, at the same 128 settings. The central 90% rank intervals describe how the ranks vary among those sampled relationships, with the fitted hyperparameters and the settings kept fixed.

| Parameter | Static effect | Static rank [interval] | Evolving effect | Evolving rank [interval] |
| --- | --- | --- | --- | --- |
| Calendar-loss scale | 20.0 | 1 [1, 1] | 20.2 | 1 [1, 1] |
| Container temperature | 5.42 | 2 [2, 2] | 5.61 | 2 [2, 2] |
| Cycling exponent | 3.56 | 3 [3, 3] | 3.83 | 3 [3, 3] |
| Cycling-loss ratio at the reference condition | 3.04 | 4 [4, 4] | 3.18 | 4 [4, 4] |
| Discharge duration | 2.39 | 5 [5, 5] | 2.14 | 6 [5, 6] |
| Rack gradient | 2.09 | 6 [6, 6] | 2.18 | 5 [5, 6] |
| Manufacturing spread | 1.04 | 7 [7, 8] | 1.01 | 7 [7, 7] |
| Degradation-price ratio | 0.995 | 8 [7, 8] | 0.533 | 10 [9, 10] |
| Cycling depth-slope multiplier | 0.666 | 9 [9, 10] | 0.669 | 8 [8, 9] |
| Initial efficiency | 0.611 | 10 [9, 10] | 0.562 | 9 [8, 10] |

Table S12. Prediction error and uncertainty-interval coverage for the refitted emulators, shown as static / evolving. Each model is checked at 60 settings withheld from fitting and by five-fold cross-validation (CV) over 600 training settings. Error is the root-mean-square error divided by the standard deviation of the outcomes being checked, with revenue errors measured after taking logarithms. Coverage is the fraction of simulator outcomes inside the corresponding nominal 95% intervals predicted by the emulator. The additional limitations noted in the table apply even where the planned criteria were met.

| Outcome | Holdout error | CV error | Holdout coverage | CV coverage | Interpretation |
| --- | --- | --- | --- | --- | --- |
| Average service within 25 years | 0.063 / 0.062 | 0.078 / 0.079 | 0.967 / 0.967 | 0.955 / 0.952 | Criteria met |
| Fifth-percentile service time | 0.125 / 0.120 | 0.124 / 0.121 | 0.950 / 0.967 | 0.940 / 0.950 | Criteria met |
| Service-time standard deviation | 0.274 / 0.260 | 0.276 / 0.265 | 0.933 / 0.933 | 0.937 / 0.943 | Error criterion not met |
| Log mean revenue | 0.059 / 0.055 | 0.070 / 0.066 | 0.950 / 0.967 | 0.940 / 0.940 | Criteria met |
| Fraction operating at 25 years | 0.142 / 0.146 | 0.236 / 0.217 | 0.967 / 0.950 | 0.902 / 0.912 | Criteria met; rankings not established |
| Log revenue per service year | 0.068 / 0.067 | 0.105 / 0.068 | 0.983 / 0.900 | 0.923 / 0.932 | Criteria met |

Table S13. Direct simulator comparison of the two price scenarios at 600 combinations of battery and operating parameters, each simulated with both price scenarios. Differences are evolving minus static, calculated before rounding. The last column gives the fifth to 95th percentiles of the differences across settings, which describe their spread, not uncertainty in the mean difference. Holdouts are excluded, and differences in the percentage still operating are expressed in percentage points.

| Outcome | Static mean | Evolving mean | Mean difference | Across-setting range |
| --- | --- | --- | --- | --- |
| Average service within 25 years (years) | 16.8 | 17.3 | 0.498 | −0.151 to 1.61 |
| Fifth-percentile service time (years) | 13.8 | 14.3 | 0.525 | −0.219 to 1.97 |
| Mean revenue ($ thousands) | 499 | 1,030 | 527 | 65.8 to 1,090 |
| Operating at 25 years (%) | 34.4 | 37.4 | 3.02 | 0 to 16 |
| Revenue per service year ($ thousands/year) | 28.3 | 54.5 | 26.2 | 9.38 to 43.7 |

## S16.1 Smaller effects and numerical checks

Discharge duration ranked fifth with static prices, and rack gradient ranked fifth with evolving prices. The degradation-price ratio had a larger estimated effect on average service with static prices than with evolving prices, 0.995 years against 0.533 years for the main statistic, and 0.846 years against 0.287 years from the mean prediction alone. These numbers measure how the outcome responds to changes over the chosen parameter ranges. They are not estimates of how uncertain the parameter values are.

Averaged over settings, the emulator predicts shorter service when any of the six leading parameters increases. For discharge duration, however, the direction differs from one setting to another. At 32% of settings with static prices and 38% with evolving prices, the emulator predicts longer average service with four hours of daily discharge than with two.

We cannot reliably order the four smallest effects on average service, ranked 7 through 10. They range from 0.533 to 1.04 years. From the mean prediction alone, they range from 0.340 to 0.846 years with static prices and from 0.287 to 0.747 years with evolving prices (Supplementary Table S8). Several of their rank intervals overlap. A parameter can also keep nearly the same rank in every sampled relationship when its effect is estimated poorly, since the main statistic includes the uncertainty about slopes (main Section 2.3).

For average revenue, the three parameters with the largest estimated effects are calendar-loss scale, discharge duration and container temperature (Supplementary Table S5). For revenue per year of service, duration ranks first and calendar-loss scale second with static prices, and the order is reversed with evolving prices (Supplementary Table S6). With static prices the degradation-price ratio ranks third. The mean predictions alone give the same leading parameters, although with evolving prices they put duration slightly ahead of calendar-loss scale for revenue per year of service, at $32,100 against $31,800 per year (Supplementary Table S8). They also show that longer discharge raises both revenue measures, while with static prices a higher degradation price lowers revenue per year of service.

The direct checks of revenue compare logarithms of revenue, so they test proportional changes. The simulated change fell inside the emulator's 90% interval in 16 of 20 comparisons for average revenue and in 14 of 20 for revenue per year of service (Supplementary Section S14).

Supplementary Tables S5 and S6 instead report changes in dollars, calculated after converting the predictions back from logarithms. Passing a check of proportional change does not show that the predicted changes in dollars, or their rankings, are accurate.

We do not treat the rankings for the fraction of modules still operating at 25 years as reliable. The emulator for that fraction predicted some values below zero or above one (Section S16), and the simulated change fell inside its 90% interval in only 4 of 20 direct comparisons. Supplementary Table S4 keeps those rankings as a record of what the emulator produced. We do not give any ranking for the variation in service time among modules, measured by the standard deviation, because its emulator did not meet the requirement on prediction error.

The leading effects on average service time changed little when we changed how the emulators were fitted and how the effects were calculated. After the stricter refit, the six largest effects changed by less than 1% and kept their order. Continuing the fitting searches from their saved hyperparameters did not change the reported rankings or the holdout results, although these searches did not show that the best possible fit had been found. Changing the numerical settings used to calculate the effects, one at a time, changed them by at most 6.2% and did not change their order (Supplementary Sections S5 and S6). These checks do not show that the emulators are accurate at every parameter setting.

We also checked the simulation records. Recalculating the six outcomes from the records of individual modules reproduced every stored summary. In all 660 pairs of static and evolving runs, the modules had the same identities, random seeds and rack positions, and their random aging factors were identical or differed by less than $10^{-13}$ (Supplementary Section S7). The early-use cycling term never became active.

We also increased calendar-loss scale from 0.5 to 2 in eight steps at four settings in each scenario. As expected when aging loss increases, the simulated average service time and fraction still operating did not increase at any of the 64 steps. The emulator, however, predicted increases at seven steps for average service time and at 19 steps for the fraction still operating. At 24 further pairs of parameter settings, all modules stayed in service for 25 years in both runs of each pair, so the change in the parameter did not change average service time or the fraction still operating. These tests check the two outcomes only at the selected settings and do not show how either one changes between them.

Different histories of weather and prices changed average service time very little. At each of 12 combinations of parameter setting and price scenario, we repeated the simulation with five different histories. The standard deviation of the resulting average service times was at most about 0.01 years, far below the limit of 0.5 years we had set before the runs. We also compared this variation with the noise variance fitted by the emulator, in six groups of two combinations each. In the four groups with any measured variation, the fitted variance was smaller than the measured variance. In the other two groups, the average service time was the same for every history, so the rule set in advance could not be applied. Supplementary Section S14 gives the full protocols, the controls on repeated runs and all the expectations we stated.

## S16.2 Full figures for all parameters and tested conditions

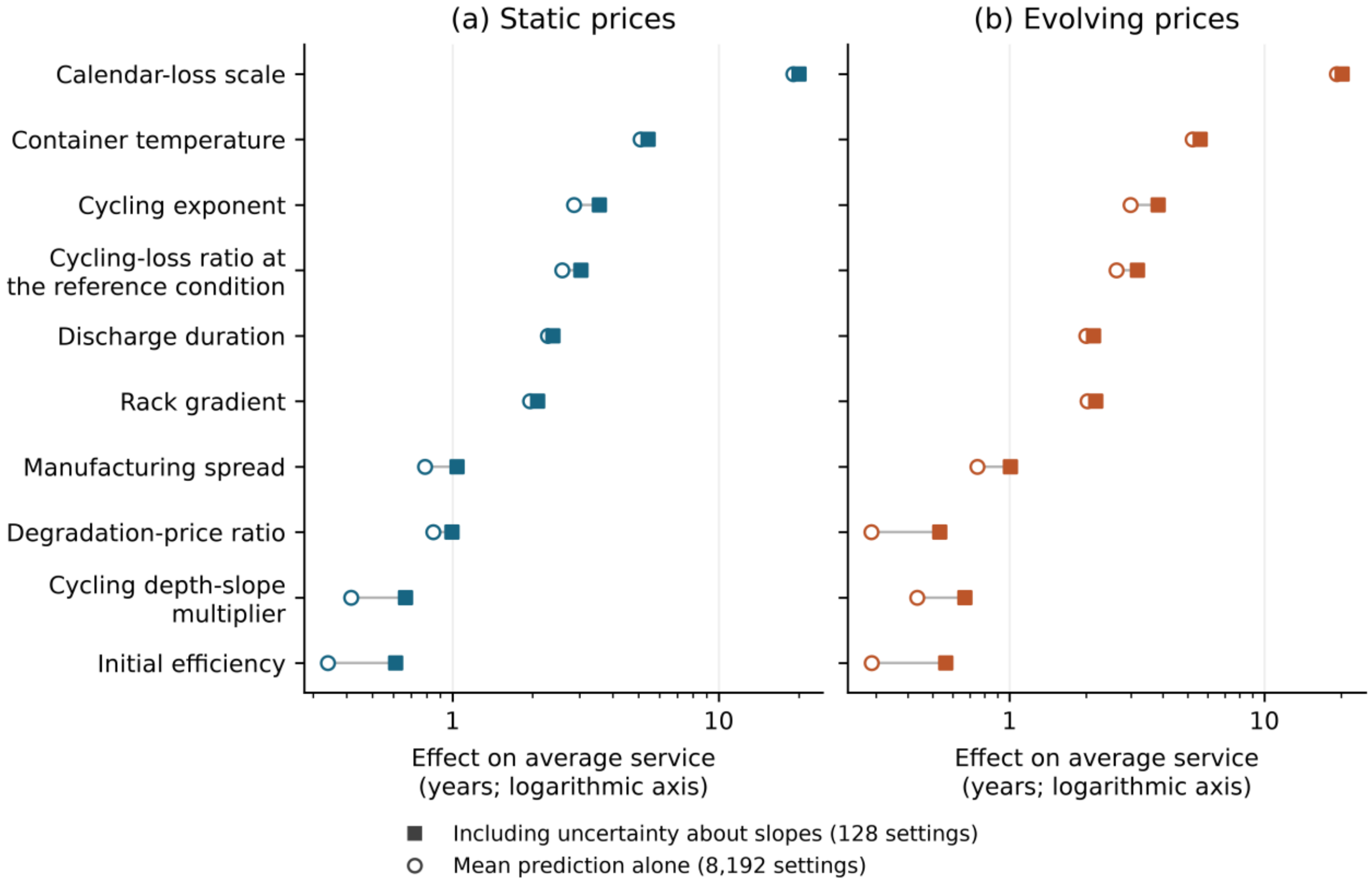

Figure S3. Two ways of summarizing a parameter's effect on average service within 25 years: (a) static prices; (b) evolving prices. Filled squares include uncertainty about the emulator's local slopes, and open circles use its mean prediction alone. The estimates use 128 and 8,192 settings, respectively, so the gap between symbols is not an exact measure of slope uncertainty. Connecting lines join the two estimates for each parameter and are not uncertainty intervals; Table S11 gives the rank intervals.

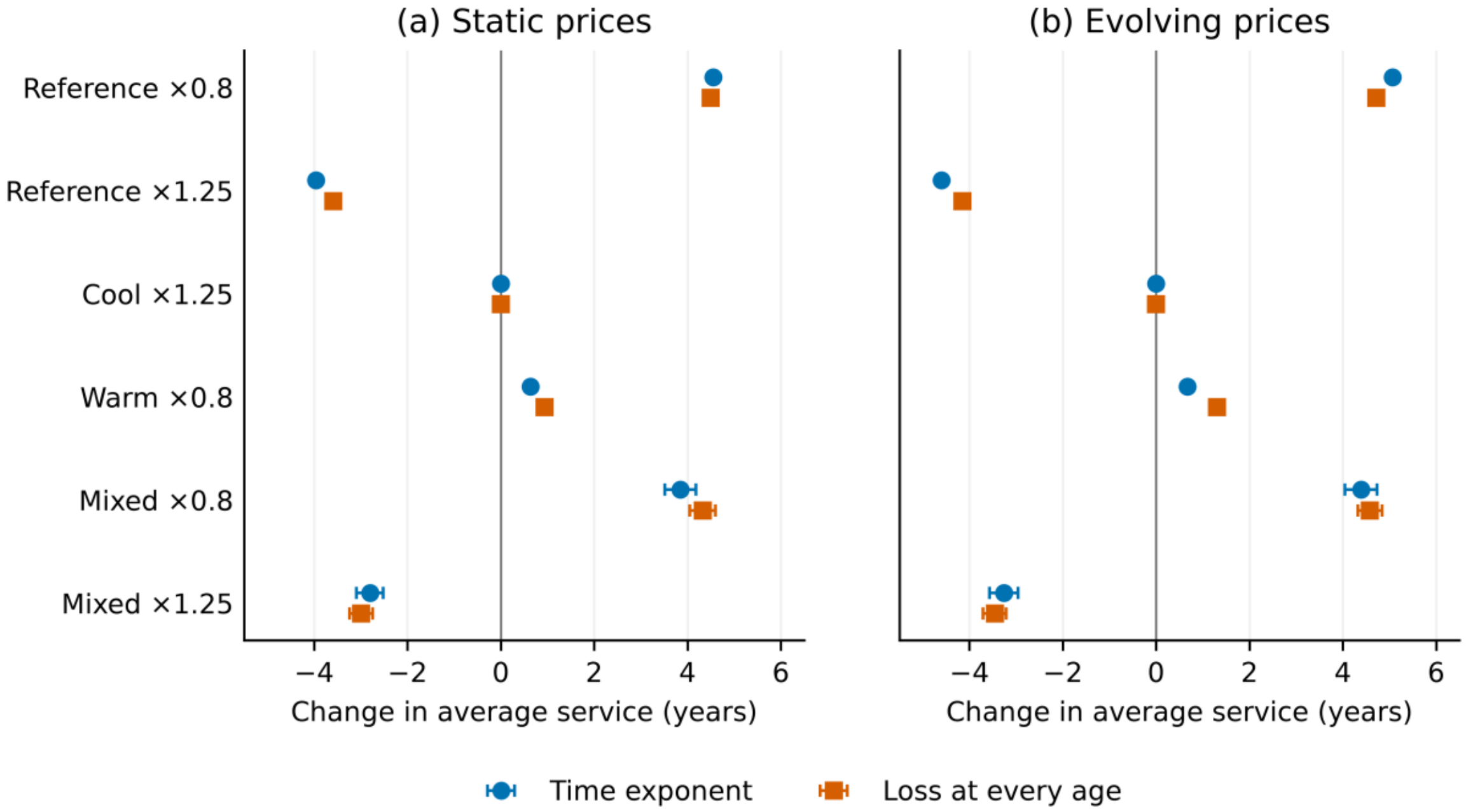

Figure S4. Changes in simulated average service within 25 years, relative to the unchanged calendar-aging curve at each setting: (a) static prices; (b) evolving prices. Circles change the time exponent while keeping the loss after one year the same at the fixed reference temperature and state of charge. Squares multiply calendar loss at every age. The same multiplier, shown beside each setting, is applied in both comparisons, and positive values mean longer service. Only multipliers within the specified range of calendar loss were included, so the cool and warm settings each have one direction. At the cool setting all modules reached 25 years. Error bars are 95% bootstrap intervals, calculated by resampling the 100 paired modules, and are hidden where they are smaller than the symbol. They treat the shared weather and price history as fixed, and they do not include uncertainty in the aging law. Supplementary Section S13 specifies the settings and the changes to the curve.

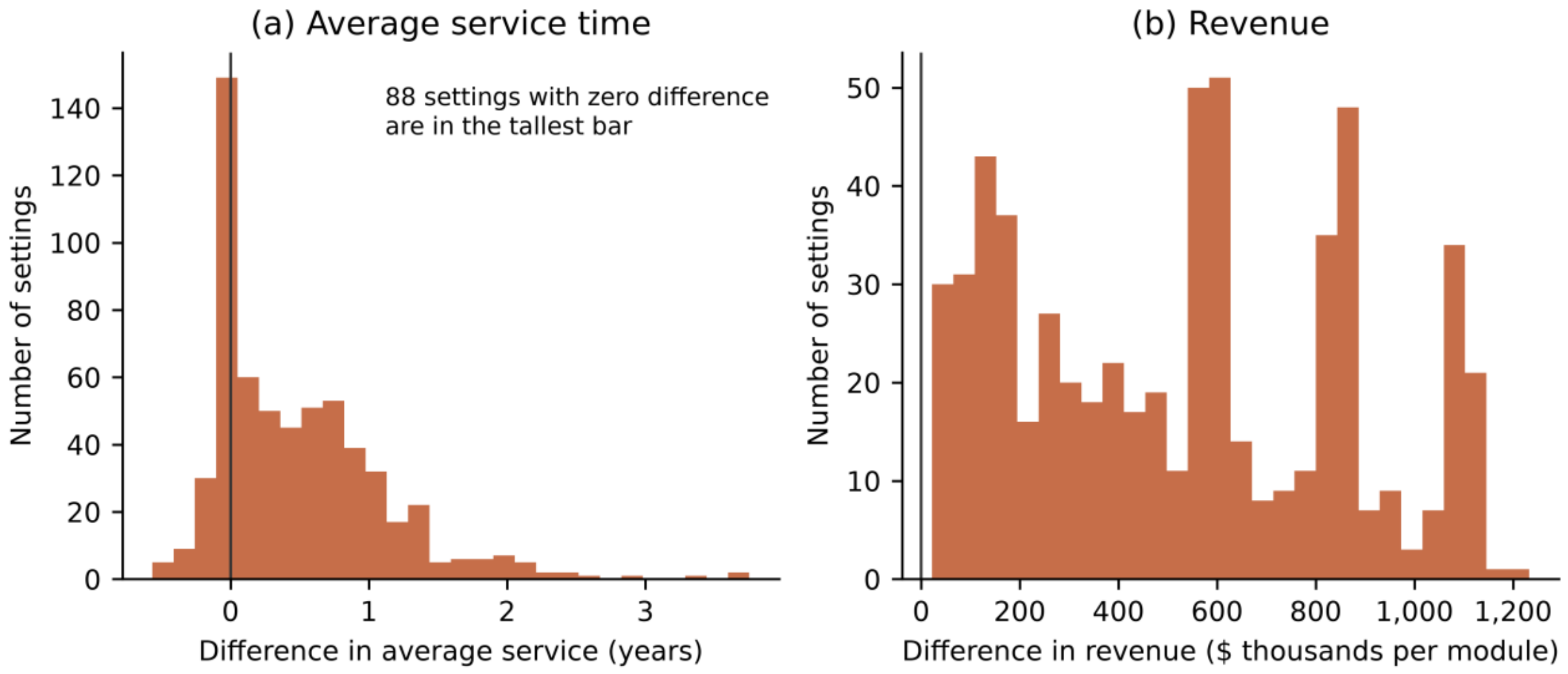

Figure S5. Differences between evolving- and static-price SAGE runs with identical battery and operating parameters, at 600 training settings: (a) average service time; (b) revenue. Each difference is evolving minus static and is calculated directly from the simulator. The histograms show how the differences vary across the 600 combinations of battery and operating parameters; they are not confidence intervals for the mean differences. The tallest bar in (a) includes 88 settings with exactly zero difference.

## S16.3 Extended background and literature overview

Citations in this overview use the reference numbers in the main manuscript. The overview provides additional context for the condensed main-text discussion.

Sensitivity analysis measures how a model's predictions change when its parameters vary over specified ranges. Each combination of parameter values is a point in a parameter space, which has one dimension for each parameter that is varied. Variance-based methods measure how much of the variation in the predicted outcomes is associated with each parameter, but they need the model to be run at many points[1]. The number of points needed to cover the space at a fixed spacing grows exponentially with the number of parameters, so a space with many parameters cannot be simulated point by point, even when each simulation is fast. An emulator is a statistical model fitted to completed simulation runs, and it estimates the outcome at any other point in the space. Gaussian processes are a common choice of emulator[6-11], because they state how uncertain each of their predictions is. In sequential design, the earlier results and their uncertainty are used to choose each new simulation, which is placed where it is expected to add the most information[12-14]. The uncertainty that an emulator states can also be checked against its errors on runs that were held back from the fit[8, 10, 15, 16].

An emulator's predictions can be summarized by slopes or by variances. A slope is the change in an outcome per unit change in a parameter, near one point in the space. Averaging the size of the slopes over many points gives a global measure, which we use in this paper. A variance measure instead describes how widely the outcome spreads as the parameter varies over its range. The two can rank the same parameter differently, for example when the outcome changes steeply over a small part of a parameter's range[17-19]. We fitted our emulators with the gpCAM software, which was developed for autonomous experiments at synchrotron and neutron facilities[20-22].

Published battery sensitivity studies mostly examine models of single cells and parameter identification, which is the estimation of model coefficients from data. Edouard et al.[23] analyzed an electrochemical and thermal aging model. Janse van Rensburg et al.[24] reduced the fifty parameters of a physics-based cell model to eight before a variance-based analysis, and Gao et al.[25] examined the sensitivity to aging parameters using sampling and partial correlations. Appiah et al.[26] developed a method of sensitivity analysis for degradation models. Alipour et al.[27] and Li et al.[28] used emulators, also called surrogate models, for sensitivity analysis of physics-based aging models. Gaussian-process emulators have also been fitted to electrochemical models[29] and to models of thermal runaway[30]. These studies examine how cells respond, and they do not examine when the modules of a fleet retire. Supplementary Table S2 compares the designs of several studies cited in this section.

Our earlier work examined strategies for durability testing of populations of cells[31]. We later predicted failure probability distributions from early measurements, and used machine learning to explore the space of cycling conditions efficiently[32, 33]. Bai and Harris tested StateFormer, a transformer neural network that forecasts a battery's state of charge, state of health and temperature, on a simulated fleet from an earlier version of SAGE and on five years of field records from residential battery systems[34]. Its forecasts stayed accurate when 1 to 10% noise was added to the measured current and voltage, and at 40 and 45 °C after training at 25 to 35 °C. The measured field voltage and temperature stayed within its uncertainty bands. The forecasts of a model trained on simulated histories depend on the simulator's assumptions about aging and operation, which is one reason to find out which of its parameters most affect service life and revenue.

Studies of whole systems examine how the choice of degradation model changes revenue and dispatch, which is the set of decisions about when to charge and discharge. Wankmüller et al. examined the revenue from arbitrage, which is buying electricity when prices are low and selling it when they are high[35]. Reniers et al. compared battery models used to optimize dispatch[36, 37]. Collath et al. calculated how uncertainty in aging models changes economic results, and examined operation that takes aging into account[38, 39]. Reniers and Howey simulated a megawatt-hour system cell by cell to compare methods of controlling its temperature[40]. Campana et al. calculated how uncertainty changes net present value (lifetime income and costs, discounted to a present value)[41], and Luerssen et al. examined the levelized cost of storage (lifetime cost divided by lifetime energy delivered)[42]. A ranking of parameters for one of these outcomes need not hold for another, so we rank the parameters separately for each outcome we study.

Uncertainty analysis and global sensitivity analysis have also been applied to energy systems[43-47], to hydrogen and thermal storage[48-50], and to simulations of the energy use of buildings[51]. For simulators with random components, such as SAGE, sequential design has been combined with Gaussian-process models in which the noise can differ from one point to another[52].

The model paper reviews in detail how studies estimate the value of storage when future electricity prices are uncertain, so here we note only the three points this study relies on. First, the hours of the day when electricity is cheap or expensive shift in a consistent direction over the years as the types of power plants supplying the grid change[53-56]. Second, studies that value storage over many years describe future prices in one of two ways: with scenarios, which are a few specified possible futures, or with random price models whose average behavior and variability stay the same over time, called stationary price processes[57-59]. Third, when the dispatch schedule accounts for the aging it causes, it changes both how much a storage system earns and how long it lasts, so revenue cannot be worked out from lifetime, or lifetime from revenue[60-65].

# S17. Supplementary references